\documentclass[11pt,letterpaper]{article}
\usepackage[T1]{fontenc}
\usepackage[utf8]{inputenc}
\usepackage{lmodern}
\usepackage[margin=1in]{geometry}
\usepackage{microtype}
\usepackage{amsmath,amssymb}
\usepackage{graphicx}
\usepackage{titling}
\usepackage{authblk}
\usepackage[numbers,sort&compress]{natbib}
\usepackage{caption}
\usepackage[section]{placeins}
\usepackage{flafter}
\usepackage{xurl}
\usepackage[hidelinks]{hyperref}

\graphicspath{{figures/}}
\predate{}\postdate{}
\hypersetup{pdftitle={Escaping the haze state: droplet activation by fluctuation-driven barrier crossing in weakly forced clouds},pdfauthor={Hamed Fahandezh Sadi et al.}}

\title{\LARGE\bfseries Escaping the haze state: droplet activation by fluctuation-driven barrier crossing in weakly forced clouds}
\author[1,*]{Hamed Fahandezh Sadi}
\author[2,*]{Fan Yang}
\author[1]{Jesse Anderson}
\author[3]{Kamal Kant Chandrakar}
\author[1]{Suryadev Pratap Singh}
\author[1]{Swafuva Varappillikudy Sulaiman}
\author[1,4]{Jae Min Yeom}
\author[1]{Will Cantrell}
\author[1,*]{Raymond A. Shaw}

\affil[1]{Department of Physics, Michigan Technological University, Houghton, Michigan 49931, USA}
\affil[2]{Brookhaven National Laboratory, Upton, New York 11973, USA}
\affil[3]{National Center for Atmospheric Research, Boulder, Colorado 80305, USA}
\affil[4]{Yonsei University, Seoul, South Korea}
\affil[*]{Corresponding authors: \href{mailto:hfahande@mtu.edu}{hfahande@mtu.edu},
\href{mailto:fanyang@bnl.gov}{fanyang@bnl.gov},
\href{mailto:rashaw@mtu.edu}{rashaw@mtu.edu}}
\date{}

\begin{document}
\maketitle

\begin{abstract}
In weakly forced or heavily polluted clouds, the mean water vapor supersaturation frequently remains below the K\"ohler critical threshold, yet turbulent supersaturation fluctuations enable aerosol particles to activate into cloud droplets. This paper explores whether the system can be described by a quantitative statistical-physics framework that treats droplet activation in subcritical environments as a noise-driven barrier-crossing process. Combining steady-state convection-cloud chamber experiments and large-eddy simulations (LES) with haze-capable microphysics, we investigate how dry aerosol size and loading influence the coexistence of haze and cloud modes. In both experiments and LES, increasing aerosol injection shifts the intermodal size distribution minimum toward smaller wet diameters, a behavior that cannot be explained by deterministic steady-state growth with K\"ohler terms. Using LES supersaturation statistics, and a kinetic potential $U(r)$ from the condensational growth law, a kinetic barrier $\Delta U$ between the stable haze state and the unstable activation threshold is defined. For subcritical mean supersaturations ($0 < \bar{s} < s_c$), the net activation rate per haze particle behaves as a Boltzmann factor proportional to $\exp[-\Delta U / (\sigma_s^2 \tau_s)]$, governed by the ratio of the potential barrier to the supersaturation variance $\sigma_s^2$. The exponential scaling yields an estimated supersaturation fluctuation timescale ($\tau_s \approx 160$ s), which is of the same order as the convection's large-scale circulation time. Departures from this model for activation kinetics mark the transition where size distribution bimodality collapses into a haze-dominated regime. This framework establishes a physical basis for parameterizing fluctuation-driven droplet activation in atmospheric models with recently-published supersaturation subgrid-scale algorithms.
\end{abstract}


\begin{samepage}
\small
\paragraph*{Significance statement.}
Standard theories of cloud formation assume that aerosol particles activate into droplets only when the population-averaged humidity exceeds a fixed threshold. In reality, polluted or weakly forced clouds frequently form well below this critical limit because turbulence generates localized humidity fluctuations. By combining cloud-chamber experiments and simulations with statistical physics, this study demonstrates that droplet activation under subcritical conditions operates as a noise-driven barrier-crossing process. This is analogous to molecular transitions over energy barriers in chemistry and physics. By mapping condensational droplet growth onto a kinetic potential barrier, the framework predicts activation rates directly from environmental turbulence statistics. This work establishes a physical foundation to parameterize cloud droplet formation in coarse-resolution models of the atmosphere.
\par
\end{samepage}
\normalsize

\section*{Introduction}

Classical K\"ohler theory defines cloud droplet activation through a deterministic thermodynamic framework where aerosol particles grow into activated droplets upon crossing a critical supersaturation barrier defined by solute and curvature effects \cite{kohler1936nucleus}. However, atmospheric cloud microphysics operates in an inherently non-equilibrium environment characterized by persistent, multi-scale supersaturation fluctuations driven by turbulent mixing and variability in updraft velocity ~\cite{kulmala1997effect,siebert2017supersaturation}. In weakly forced, polluted, or subcritical environments, where the mean supersaturation remains below the classical K\"ohler threshold, turbulent fluctuations can induce localized, transient excursions above the activation barrier, enabling aerosol particles to activate into cloud droplets ~\cite{Chandrakar2016, Prabhakaran2020, shawon2021dependence}. This fluctuation-driven activation is a fundamentally different approach to the classical, deterministic paradigm, demonstrating that droplet activation in turbulent clouds is a dynamic, stochastic transition rather than a simple static threshold event.

Recent theoretical advances have sought to formalize this non-equilibrium behavior by framing cloud droplet activation through the lens of nonlinear dynamics and kinetic potential theory. Arabas and Shima~\cite{arabas2017ccn} demonstrated that the underlying condensational growth dynamics exhibit intrinsic nonlinearities, giving rise to saddle-node bifurcations, state hysteresis, and distinct dynamical timescales near the activation threshold. Extending this perspective into a stochastic framework, Santos-Guti\'errez et al. ~\cite{SantosGutierrez2024} formulated a Brownian model of droplet growth in which the thermodynamic K\"ohler curve is mapped onto an effective kinetic potential well, describing the coexistence of unactivated haze particles and activated cloud droplets as metastable states within stationary Gibbs distributions. In this mathematical formulation, droplet activation is cast as a noise-driven barrier-crossing process analogous to Kramers' escape rate theory in classical statistical physics \cite{kramers1940brownian}.

Despite these conceptual breakthroughs, a quantitative treatment of droplet activation using kinetic potential theory remains incomplete. Specifically, it remains unclear how key physical parameters, including aerosol chemical composition, dry size distributions, phase relaxation timescales, and turbulent dissipation rates, explicitly determine the nature of the potential barrier and the quantitative understanding of how fluctuations drive activation over that barrier. We address these questions using experiments and simulations of droplet activation in a convection-cloud chamber, with a dynamic steady-state cloud that balances activation and sedimentation. The measurements motivate the approach and constrain the relevant parameter space, and the simulations provide access to the water vapor supersaturation field not accessible in measurements. The results are interpreted using a quantitative framework that unifies stochastic kinetic potential theory with microphysical condensational growth equations to describe activation rates in weakly-forced, polluted clouds.

\section*{Results}

\subsection*{A Steady-State Model of the Intermodal Minimum}

Laboratory experiments have shown that haze and cloud modes can coexist in weakly forced, polluted clouds~\cite{Prabhakaran2020,shawon2021dependence}. Furthermore, large eddy simulations (LES) and experiments have explored how haze and cloud modes interact with each other within a turbulent flow \cite{yang2025microphysics,FahandezhSadi2026Correlations}. In direct numerical simulations (DNS) of turbulent cloud-chamber convection, Chandrakar et al.~\cite{chandrakar2026supersaturation} found that the minimum between these modes occurs near the K{\"o}hler critical radius under polluted conditions and at a larger radius under clean conditions (their Fig.~1b). These findings motivate further examination of the details of how activation and condensational growth influence the haze and cloud modes, and how they are related to the fluctuation-influenced and fluctuation-dominated activation regimes suggested by Prabhakaran et al.~\cite{Prabhakaran2020}. To set the stage for the subsequent investigation, we consider whether a simple steady-state model can account for the displacement of the haze-cloud minimum toward the critical activation radius, as aerosol loading is increased.

To establish a reference for this behavior, we examine the growth of haze and cloud droplets near the critical activation radius in a convection chamber with continuous aerosol injection. Using the approximate K{\"o}hler equilibrium supersaturation, the condensational growth rate of a droplet with a radius of $r$ is~\cite{RogersYau1989}
\begin{equation}
    \begin{aligned}
        \dot r&=\frac{\xi}{r}\left[s-s_{\mathrm{K}}(r)\right],\\
        s_{\mathrm{K}}(r)&=\frac{a}{r}-\frac{b}{r^3},
    \end{aligned}
    \label{eq:dsd_growth}
\end{equation}
where $s$ is supersaturation, $\xi$ is the condensational growth coefficient, and $a$ and $b$ represent the curvature and solute contributions, respectively. We assume constant $s$, $\xi$, $a$, and $b$ in the analysis below. We consider the growth of haze and cloud droplets within a small radius interval near the critical radius: small haze particles enter this interval at a constant rate maintained by constant aerosol injection, activate into cloud droplets, grow by condensation at a constant supersaturation $s$, and leave this interval when they are large enough. There are no droplet sources and losses within the radius interval under consideration. Under these assumptions, the droplet size distribution ($f(r)$, denoting droplet number concentration per unit wet droplet radius) evolves by condensational growth according to the continuity equation
\begin{equation}
    \frac{\partial f}{\partial t}
    +\frac{\partial}{\partial r}\left(f\dot r\right)=0.
    \label{eq:dsd_continuity}
\end{equation}
At steady state, $f\dot r=c_k$, where $c_k>0$ is the constant number flux and equals aerosol injection rate. Substitution of Eq.~\ref{eq:dsd_growth} yields
\begin{equation}
    f(r)=\frac{c_k}{\xi}\,
    \frac{r}{s-a/r+b/r^3}.
    \label{eq:dsd_steady_density}
\end{equation}
A positive growth flux through the entire activation region requires $s>s_{\mathrm{c}}$, where $s_{\mathrm{c}}$ is the K{\"o}hler critical supersaturation.

The critical radius and supersaturation are
$r_{\mathrm{c}}=\sqrt{3b/a}$ and
$s_{\mathrm{c}}=2a/(3r_{\mathrm{c}})$. Defining
$\tilde{r}=r/r_{\mathrm{c}}$ and $\tilde{s}=s/s_{\mathrm{c}}$ gives
$s_{\mathrm{K}}/s_{\mathrm{c}}
=3/(2\tilde{r})-1/(2\tilde{r}^3)$, so
Eq.~\ref{eq:dsd_steady_density} becomes
\begin{equation}
    f(\tilde{r})=\frac{c_k r_{\mathrm{c}}}{\xi s_{\mathrm{c}}}
    \left(
        \frac{\tilde{s}}{\tilde{r}}
        -\frac{3}{2\tilde{r}^2}
        +\frac{1}{2\tilde{r}^4}
    \right)^{-1}.
    \label{eq:dsd_dimensionless}
\end{equation}
Setting the derivative with respect to $\tilde{r}$ to zero shows that the nonzero stationary points satisfy
\begin{equation}
    \tilde{s}\tilde{r}^3-3\tilde{r}^2+2=0.
    \label{eq:dsd_linear_extrema}
\end{equation}

Within the supercritical regime considered here (i.e., $s>s_{c}$ and thus $\tilde{s}>1$), $f(\tilde{r})$ has a distinct local maximum and minimum only for $1<\tilde{s}<\sqrt{2}$. The smaller positive root of Eq.~\ref{eq:dsd_linear_extrema} locates a local maximum of $f(\tilde{r})$, representing a haze-mode peak. The larger positive root locates the subsequent local minimum of $f(\tilde{r})$ at a larger wet radius ($\tilde{r}_{\min}$), which separates the haze and cloud modes. For $\tilde{s}>\sqrt{2}$,
$f(r)$ increases monotonically with radius, indicating a single cloud mode with no haze mode.

In the near-critical limit (i.e., $\tilde{s}\to1^{+}$), where the condensational growth bottleneck is most pronounced, the radius of local minimum of $f(\tilde{r})$ approaches
\begin{equation}
    \lim_{\tilde{s}\to1^{+}}\tilde{r}_{\min}=\lim_{\tilde{s}\to1^{+}}
    \frac{r_{\min}}{r_{\mathrm{c}}}
    =1+\sqrt{3}\simeq2.732.
    \label{eq:dsd_minimum_limits}
\end{equation}
As supersaturation increases, the local maximum and minimum become less distinct. In the limit $\tilde{s}\to\sqrt{2}^{-}$, $r_{\min}/r_{\mathrm{c}}\to\sqrt{2}\simeq1.414$, where the two extrema merge. Although particle removal is neglected in this analysis, numerical solutions that include removal show little change in $r_{\min}$ for the conditions examined.

For later comparison with experiments and simulations, we examine the droplet size distribution in logarithmic radius, $g(\ln r)$, and find that it also has a distinct local maximum and minimum for $1<\tilde{s}<\sqrt{27/20}\simeq1.162$ (see detailed derivation in the \textit{SI Appendix}). In the near-critical limit, the normalized radius at the minimum
of $g(\ln r)$ approaches
\begin{equation}
    \lim_{\tilde{s}\to1^{+}}\frac{r_{\min}}{r_{\mathrm{c}}}
    =\frac{5+\sqrt{105}}{8}\simeq1.906.
    \label{eq:dsd_log_minimum_limits}
\end{equation}
As supersaturation increases, $r_{\min}$ decreases. The two extrema
merge as $\tilde{s}\to\sqrt{27/20}^{-}$, with
$r_{\min}/r_{\mathrm{c}}\to\sqrt{5/3}\simeq1.291$.
Above this supersaturation, $g(\ln r)$ increases monotonically with radius.

The simple model above predicts a bimodal droplet size distribution, with a haze mode separated from the cloud mode by a local minimum, when the supersaturation is near the critical supersaturation from above. The local minimum decreases with the increase of $\tilde{s}$. In the near critical limit ($\tilde{s}\to1^{+}$), $\tilde{r}_{\min}\to2.732$ for $f(r)$ and $\tilde{r}_{\min}\to1.906$ for $g(\ln r)$. In the limit that the local minimum disappears, $\tilde{r}_{\min}\to1.414$ for $f(r)$ and $\tilde{r}_{\min}\to1.291$ for $g(\ln r)$. These conclusions only hold when $s$ is larger than $s_{c}$ and is a constant. Under weak thermal forcing and high aerosol loading, the mean supersaturation can instead be subcritical ($\bar{s}<s_{\mathrm{c}}$) while turbulent fluctuations still permit activation~\cite{Prabhakaran2020}, a regime outside the assumptions of this model. We therefore use this simple model as a reference for the local distribution near $r_{c}$ and turn to chamber experiments and LES to examine how dry aerosol size and loading affect the minimum in a fluctuating environment.

\subsection*{Experimental Overview}

We used the Michigan Technological University $\Pi$ convection--cloud chamber to investigate how dry aerosol size and aerosol loading affect the minimum between the haze and cloud modes. Continuous aerosol injection and thermally driven transport of heat and water vapor sustain a turbulent cloud, allowing particle size distributions to be measured under statistically steady conditions~\cite{Chandrakar2016}.

Sodium chloride (NaCl) aerosols were size-selected using an Aerodynamic Aerosol Classifier (AAC) and continuously introduced into the chamber. The selected sizes are reported as dry mobility diameters of 71, 82,
107, and 130\,nm. For each dry diameter, the aerosol number concentration in the injected air stream was set to 40k, 100k, 200k, or 300k\,$\mathrm{cm^{-3}}$, where k denotes $10^3$. For the fixed injection flow used in these experiments, these concentrations correspond to aerosol injection rates per unit chamber volume of approximately 1.06, 2.65, 5.30, and 7.95\,$\mathrm{cm^{-3}\,s^{-1}}$, respectively. The experiments were performed at a mean temperature of $20\,^{\circ}\mathrm{C}$ and bottom-to-top temperature differences of $\Delta T=11$ and $13\,\mathrm{K}$, giving 16 combinations of dry diameter and injection concentration at each temperature difference. This design allows comparisons of dry aerosol size and injection concentration at fixed particle composition and thermal forcing.

A key feature of the measurement configuration was the placement of the WELAS optical particle counter's sensing head directly inside the chamber to minimize particle losses and changes in wet particle size along an external sampling line. A separate comparison of internal and external sampling showed differences in the haze-particle portion of the measured size distribution (\textit{SI Appendix}, Fig.~\ref{fig:si_welas_sampling}), motivating the internal configuration used here. Sampling procedures and data processing are described in Materials and Methods.

The main text focuses on 10-min averaged size distributions at $\Delta T=13\,\mathrm{K}$. The corresponding distributions at $\Delta T=11\,\mathrm{K}$ are presented in the \textit{SI Appendix}, Fig.~\ref{fig:si_dsd_11K}.

\subsection*{Haze and Cloud Modes and the Intermodal Minimum}

\begin{figure}[tbp]
    \centering
    \includegraphics[width=\linewidth]{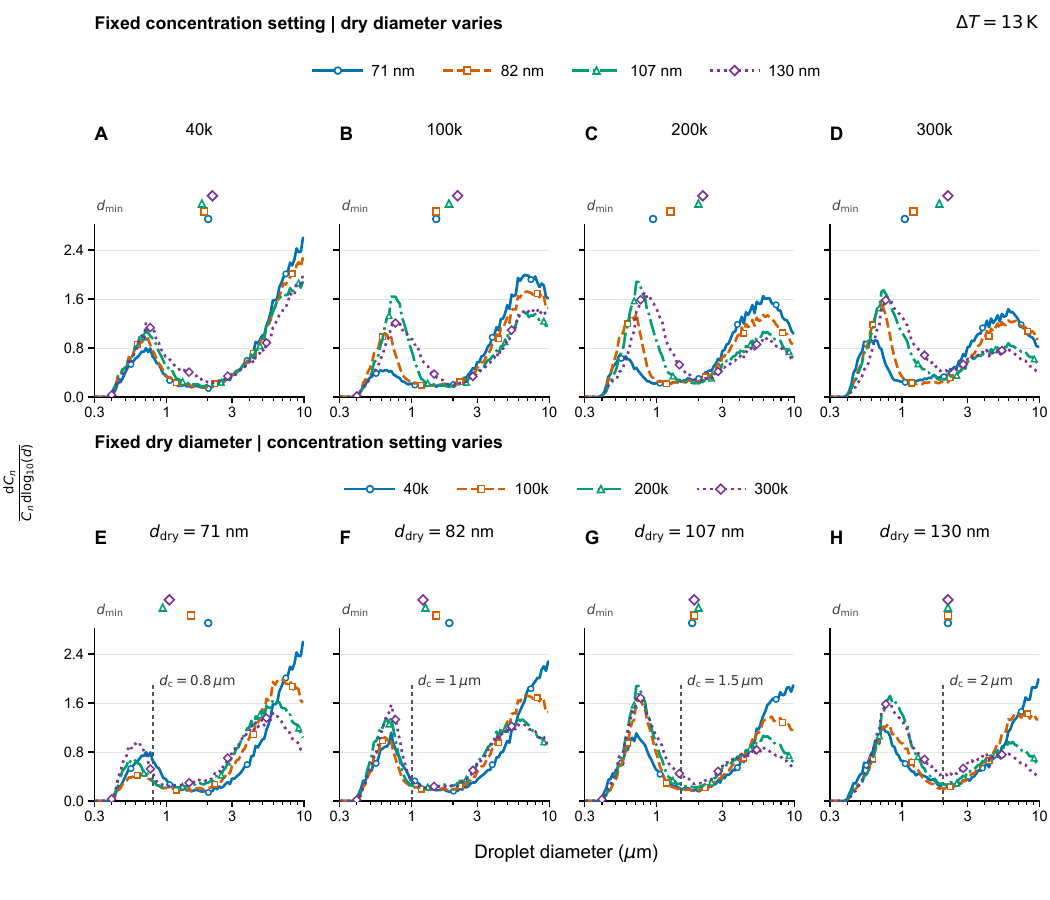}
    \caption{
    \textbf{Haze and cloud modes and the intermodal minimum at
    $\Delta T=13\,\mathrm{K}$.}
    Normalized droplet size distributions measured using
    WELAS; each curve represents a 10-min average.
    (\textbf{A--D}) Dry mobility diameters of 71, 82, 107, and
    130\,nm compared at fixed aerosol injection concentrations
    of 40k, 100k, 200k, and
    300k\,$\mathrm{particles\,cm^{-3}}$, respectively, where
    k denotes $10^3$.
    (\textbf{E--H}) The same 16 distributions regrouped at fixed
    dry mobility diameters of 71, 82, 107, and 130\,nm,
    respectively, with injection concentration varied within
    each panel.
    Colors, line styles, and symbols identify the varied
    quantity in each row, as specified by the legends.
    The ordinate is
    $\mathrm{d}C_n/C_n\mathrm{d}\log_{10}(d)$,
    where $C_n$ is the total measured particle number
    concentration.
    Each bin concentration is normalized by $C_n$ and its
    logarithmic bin width.
    Open symbols above the panels mark the intermodal minimum,
    $d_{\min}$; their vertical offsets are for readability and
    do not represent concentration.
    Gray dashed vertical lines in (\textbf{E--H}) indicate the
    adopted K{\"o}hler critical diameters,
    $d_{\mathrm{c}}=0.8$, 1.0, 1.5, and
    2.0\,$\mu\mathrm{m}$, respectively.
    In (\textbf{B--D}), haze-mode peaks and minima generally
    shift toward larger diameters with increasing dry aerosol
    size. Cloud-mode peak positions vary little with dry
    aerosol size but generally shift toward smaller diameters
    with increasing injection concentration.
    The minimum is more sensitive to injection concentration
    for 71 and 82\,nm aerosols than for 107 and 130\,nm aerosols.
    }
    \label{fig:dsd_13K}
\end{figure}

Figure~\ref{fig:dsd_13K} compares normalized particle size distributions measured at $\Delta T=13\,\mathrm{K}$ for different combinations of dry aerosol size and injection concentration. All distributions are bimodal, with a clear haze mode and a local minimum that separates haze particles from cloud droplets. At a fixed aerosol injection concentration, the cloud-mode peak diameter is largely insensitive to the injected dry aerosol sizes (Fig.~\ref{fig:dsd_13K}\textit{A--D}), consistent with recent chamber experiments~\cite{Gali2026}. In contrast, the haze-mode peak shifts toward larger particle diameters as the dry aerosol diameter increases. This is consistent with the increasing critical activation diameter with dry aerosol size. For a fixed dry aerosol size, the cloud-mode peak shifts toward smaller diameters as the aerosol injection concentration increases (Fig.~\ref{fig:dsd_13K}\textit{E--H}). This shift is consistent with enhanced competition for water vapor: under fixed thermal forcing, a stronger collective condensational sink can lower the mean supersaturation and damp supersaturation fluctuations, limiting individual droplet growth and reducing broadening of the size distribution~\cite{Chandrakar2016}.

Open symbols above all eight panels in Figure~\ref{fig:dsd_13K} mark the intermodal minimum, $d_{\min}$, between the haze and cloud modes. Results show that, at a fixed aerosol injection concentration, $d_{\min}$ generally shifts toward larger droplet diameters as the dry aerosol diameter increases (Fig.~\ref{fig:dsd_13K}\textit{B--D}), except for 40 k\, case where $d_{\min}$ slightly decreases as the dry aerosol diameter increases from 71 to 107\,nm, then increases for 130\,nm aerosols (Fig.~\ref{fig:dsd_13K}\textit{A}). The response of $d_{\min}$  to increasing injection concentration also depends on dry aerosol size (Fig.~\ref{fig:dsd_13K}\textit{E--H}). For 71\,nm aerosols, $d_{\min}$ decreases from approximately 2 to 1\,$\mu\mathrm{m}$ as the injection concentration increases from 40k to 300k\,$\mathrm{cm^{-3}}$. For 82\,nm aerosols, the minimum decreases from approximately 1.88 to 1.21\,$\mu\mathrm{m}$ across the four injection concentrations. Note that the shifts in $d_{\min}$ for 71 and 82\,nm aerosols span approximately 21 and 12 WELAS size-bin intervals, respectively, so they are significant. Details of the size-bin resolution are provided in the \textit{SI Appendix}. However, $d_{\min}$ is insensitive to injection concentration for 107 and 130\,nm aerosols. This is likely a result of the critical activation supersaturation $s_c$ increasing with decreasing aerosol size.

Although observed distributions are bimodal, consistent with the analytical model, the observed minima are not all confined to the interval predicted for the logarithmic density, $1.291<d_{\min}/d_{\mathrm{c}}<1.906$. Moreover, increasing aerosol loading generally shifts the minimum toward smaller rather than larger sizes. The trend is most evident for 71 and 82\,nm aerosols, the sizes with the largest $s_c$, where increasing injection generally shifts the minimum toward smaller diameters. Increasing aerosol loading lowers the mean supersaturation, so the analytical model predicts a shift toward larger sizes as $\tilde{s}$ decreases. These observations indicate that the constant-supersaturation model does not capture the response of local minimum to aerosol loading. Because supersaturation fluctuations are present in the chamber, our results suggest that haze-cloud minima demand a reconsideration in the supersaturation-fluctuation-influenced activation regime posited by Prabhakaran et al. \cite{Prabhakaran2020}. For example, activation also depends on the time required to traverse the growth bottleneck: at comparable $\tilde{s}>1$, particles formed on larger dry aerosols can require longer to cross this region~\cite{FahandezhSadi2026}, and supersaturation fluctuation can play an important role in droplet activation and growth. Assessing these effects requires accurate estimates of the mean supersaturation and its fluctuations. Such measurements are challenging in turbulent clouds~\cite{anderson2024droplet} and are unavailable at sufficient precision for the present experiments. We therefore turn to LES to obtain these statistics and examine the injection-dependent behavior of the minimum.

\FloatBarrier
\subsection*{LES Results}

We use LES to examine how aerosol injection affects the intermodal minimum at fixed dry particle size and thermal forcing. The simulations use the haze-capable bin microphysics scheme described by Yang et al.~\cite{yang2023intercomparison}, which represents activation properly by explicitly calculating the condensational growth of haze particles and cloud droplets in the simulated supersaturation field. Monodisperse NaCl aerosols with a dry diameter of 125\,nm are continuously introduced into the chamber. The chamber setup follows Yang et al.~\cite{yang2025microphysics}, with bottom, top, and sidewall temperatures maintained at 300, 280, and 290\,K, respectively, and all surfaces saturated with respect to water.

Here, we examine 52 aerosol injection rates spanning 0.5--30\,$\mathrm{cm^{-3}\,s^{-1}}$ and refine the particle-size grid to resolve the intermodal minimum more finely. The distribution is represented by 120 size bins, with particle mass doubling every four bins, starting from 0.1 $\mu$m. To reduce boundary effects, two layers of grid points nearest each boundary (e.g., top, bottom, sidewalls) are excluded from analysis. For each injection rate, particle concentration in each bin is averaged over the remaining interior grid points and over seven snapshots saved after the simulation reaches a statistically steady state. The averaged bin concentrations are then normalized by the total particle concentration and divided by each bin's logarithmic width to obtain the normalized distribution.

\begin{figure}[tbp]
    \centering
    \includegraphics[width=\linewidth]{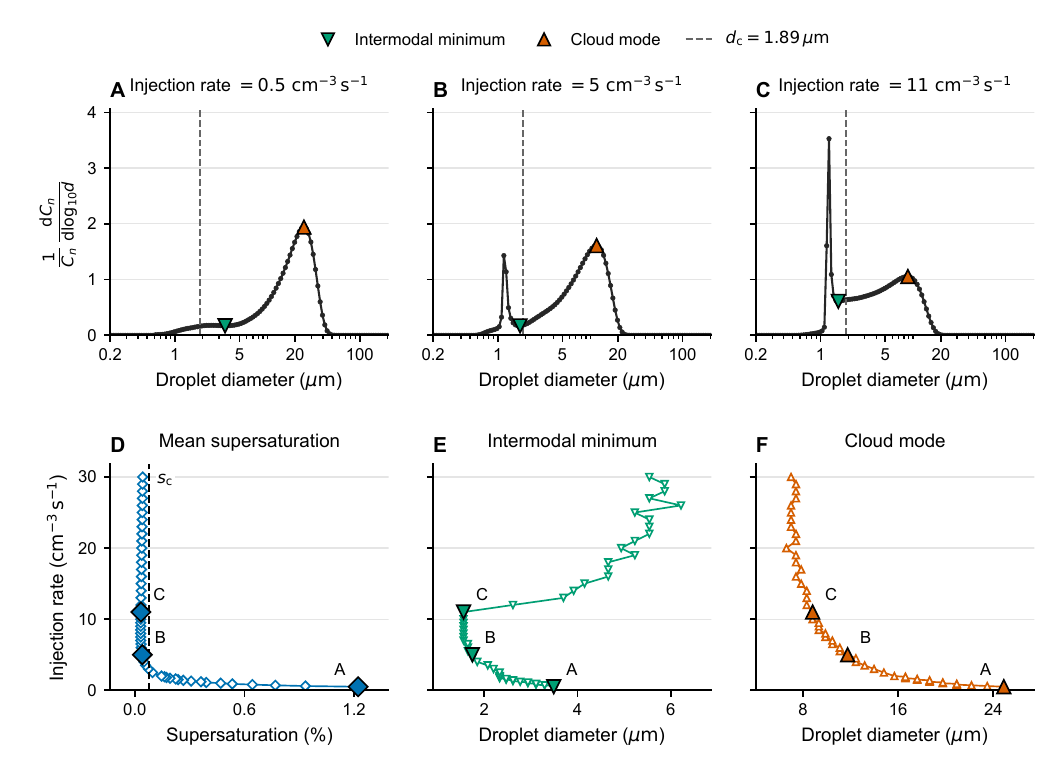}
    \caption{
    \textbf{LES size distributions and injection-dependent changes in
    the intermodal minimum.}
    Simulations use monodisperse NaCl aerosols with a dry diameter of
    125\,nm under fixed thermal forcing.
    (\textbf{A--C}) Normalized size distributions at injection rates
    of 0.5, 5, and 11\,$\mathrm{cm^{-3}\,s^{-1}}$, respectively.
    Bin concentrations are averaged over the chamber interior and
    seven snapshots before normalization. The ordinate is
    $\mathrm{d}C_n/C_n\mathrm{d}\log_{10}(d)$, where $C_n$ is
    the total particle concentration over the modeled diameter range. Each bin concentration is normalized by $C_n$ and its
    logarithmic bin width. Green downward-pointing triangles
    mark the intermodal minimum, and orange upward-pointing triangles
    mark the cloud-mode peak. Gray dashed vertical lines indicate
    $d_{\mathrm{c}}=1.89\,\mu\mathrm{m}$.
    (\textbf{D--F}) Mean supersaturation, intermodal-minimum diameter,
    and cloud-mode peak diameter across 52 injection rates spanning
    0.5--30\,$\mathrm{cm^{-3}\,s^{-1}}$, with injection rate on the
    vertical axis. Open blue diamonds, green triangles, and orange
    triangles represent the simulated cases in the respective panels;
    larger filled symbols labeled A, B, and C identify the cases
    shown in the top row. The black dashed line in (\textbf{D}) marks
    $s_{\mathrm{c}}\simeq0.077\%$. Minima and cloud peaks are
    shown where the corresponding local extrema are identified.
    The full injection-rate sequence is shown in Movie~S1.
    }
    \label{fig:les_dsd}
\end{figure}

Figure~\ref{fig:les_dsd}\textit{A--C} shows normalized distributions at injection rates of 0.5, 5, and 11\,$\mathrm{cm^{-3}\,s^{-1}}$. Across these cases, the haze mode becomes more pronounced and the cloud mode shifts toward smaller diameters, from approximately 24.9 to 11.7 and 8.8\,$\mu\mathrm{m}$, respectively. The intermodal minimum also shifts leftward, from approximately 3.49 to 1.75 and 1.56\,$\mu\mathrm{m}$. Because the dry aerosol size is fixed, these changes occur without a change in the adopted K{\"o}hler critical diameter. The A-to-C displacement is statistically significant, spanning approximately 14 size-bin intervals. Local bin widths and the limitations of this resolution-based comparison are discussed in the \textit{SI Appendix}.

For injection rates of 0.5--2.5\,$\mathrm{cm^{-3}\,s^{-1}}$, the mean supersaturation is supercritical, and the intermodal minimum decreases from approximately 3.49 to 2.33\,$\mu\mathrm{m}$ as the injection
rate increases (Fig.~\ref{fig:les_dsd}\textit{D,E}), corresponding to $d_{\min}/d_{\mathrm c}\simeq1.85$ and 1.23, respectively. These values are close to the theoretical range for the logarithmic density, bounded by the merging limit of approximately 1.291 and the near-critical limit of approximately 1.906. Both intervals span approximately $0.61\,d_{\mathrm c}$, although the LES minimum extends slightly below the theoretical lower limit.

At injection rates of $3\,\mathrm{cm^{-3}\,s^{-1}}$ and higher, the mean supersaturation becomes subcritical  (Fig.~\ref{fig:les_dsd}\textit{D}). The size distribution remains bimodal even though the mean supersaturation is subcritical, as shown by two examples at injection rates of 5 and 11\,$\mathrm{cm^{-3}\,s^{-1}}$ (Fig.~\ref{fig:les_dsd}\textit{B} and \textit{C}, respectively), where the mean supersaturations are approximately 0.041\% and 0.033\%, respectively, both below $s_{\mathrm c}\simeq0.077\%$. This coexistence of haze and cloud droplets is consistent with activation supported by supersaturation fluctuations, through which particles can experience locally supercritical conditions even when the mean is subcritical~\cite{Prabhakaran2020}.

The complete injection-rate series reveals a nonmonotonic response of the detected minimum (Fig.~\ref{fig:les_dsd}\textit{E}). The minimum initially moves toward smaller diameters and remains in the same resolved size bin, near 1.56\,$\mu\mathrm{m}$, over injection rates of approximately 7--11\,$\mathrm{cm^{-3}\,s^{-1}}$. At larger aerosol injection rates, the detected minimum moves back toward larger diameters, reaching approximately 5-6\,$\mu\mathrm{m}$ (Fig.~\ref{fig:les_dsd}\textit{E}). Interpretation of this returning branch as an intermodal minimum requires that a distinct cloud mode remain identifiable; once that mode is no longer resolved, an intermodal minimum cannot be assigned. Movie~S1 presents the full sequence of averaged distributions, with one frame for each of the 52 injection rates.

The displacement toward smaller sizes in the selected LES cases is consistent with the experimental response for 71 and 82\,nm aerosols and with the clean-to-polluted shift reported in previous DNS study~\cite{chandrakar2026supersaturation}. This qualitative agreement in the direction of the shift across experiments, LES, and DNS motivates examining the activation dynamics in the subcritical regime. In the following subsection, we use the LES supersaturation statistics to evaluate a kinetic potential barrier model for haze-to-cloud activation.

\FloatBarrier
\subsection*{Kinetic Potential Barrier}
In this model, K{\"o}hler growth and the mean supersaturation determine a kinetic potential barrier between the stable haze state and the unstable activation threshold~\cite{abade2018broadening}. Supersaturation fluctuations of sufficient amplitude and duration enable particles to cross this barrier and grow into cloud droplets, even when the mean supersaturation is below the critical value. This description is consistent with previous studies of activation in turbulent environments~\cite{Prabhakaran2020,SantosGutierrez2024}.

The physical analogy is thermal activation. An energy barrier $\Delta E$ introduces the exponential factor $\exp[-\Delta E/(k_{\mathrm{B}}T)]$, where $k_{\mathrm{B}}$ is Boltzmann's constant: the barrier opposes a transition, while thermal fluctuations enable its crossing. Kramers' theory relates this dependence to the escape rate from a metastable state~\cite{Hanggi1990}. In our model, K{\"o}hler growth determines the kinetic barrier, and supersaturation fluctuations provide the random forcing. The rate of barrier crossing depends on the kinetic barrier height, the variance of the supersaturation fluctuations, and their correlation time.

To make a quantitative evaluation of this kinetic potential theory for activation, we write the supersaturation as $s(t)=\bar{s}+s'(t)$, where $\bar{s}$ is the mean and $s'(t)$ is the fluctuation. The condensational growth law is
\begin{equation}
    \begin{aligned}
        \frac{\mathrm{d}r}{\mathrm{d}t}
        &= \frac{\xi}{r}
           \left[\bar{s}-s_{\mathrm{K}}(r)+s'(t)\right],\\
        s_{\mathrm{K}}(r)&=\frac{a}{r}-\frac{b}{r^3},
    \end{aligned}
    \label{eq:kinetic_growth}
\end{equation}
where $\xi$ is the condensational growth coefficient.

\begin{figure}[tbp]
    \centering
    \includegraphics[width=\linewidth]
    {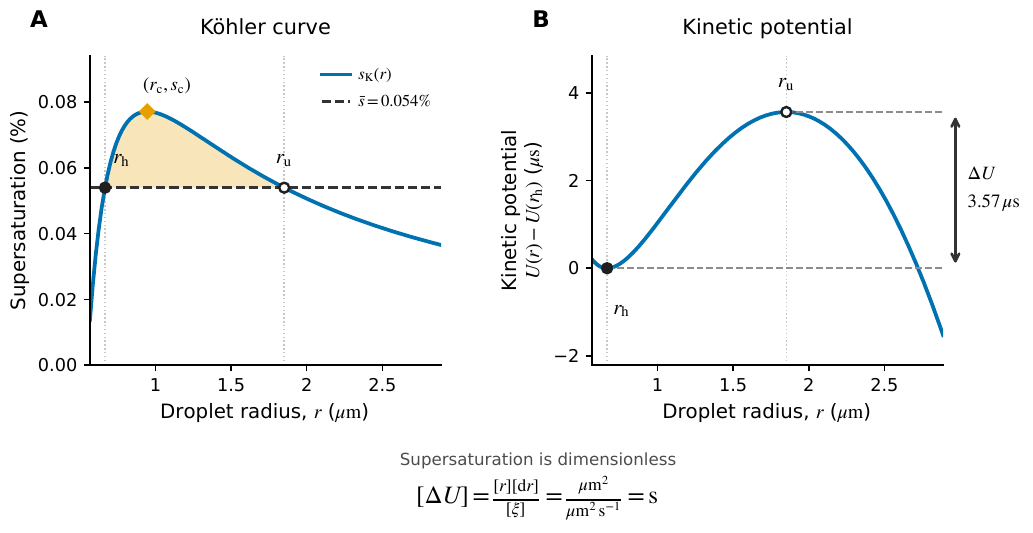}
    \caption{\textbf{Kinetic potential barrier at subcritical
    mean supersaturation.}
    (\textbf{A}) K{\"o}hler equilibrium supersaturation
    $s_{\mathrm{K}}(r)=a/r-b/r^3$ (blue) and subcritical
    mean supersaturation $0<\bar{s}<s_{\mathrm{c}}$
    (black dashed line). Shading identifies the interval
    where $s_{\mathrm{K}}(r)>\bar{s}$ and the mean
    environment opposes growth. The orange diamond marks
    the critical point $(r_{\mathrm{c}},s_{\mathrm{c}})$.
    (\textbf{B}) The corresponding kinetic potential,
    $U(r)-U(r_{\mathrm{h}})$, displayed in microseconds.
    The arrow marks the barrier
    $\Delta U=U(r_{\mathrm{u}})-U(r_{\mathrm{h}})
    \simeq3.57\,\mu\mathrm{s}$.
    Filled and open circles identify the stable haze
    radius $r_{\mathrm{h}}$ and unstable threshold
    $r_{\mathrm{u}}$, respectively.
    The barrier is calculated from the weighted integral
    $\Delta U=\xi^{-1}
    \int_{r_{\mathrm{h}}}^{r_{\mathrm{u}}}
    [s_{\mathrm{K}}(r)-\bar{s}]\,r\,\mathrm{d}r$
    (Eq.~\ref{eq:kinetic_barrier}); the ordinary shaded
    area in (\textbf{A}) identifies the deficit but does
    not include the weight $r/\xi$.
    The expression beneath the panels shows the resulting
    time units, with square brackets denoting units.
    The calculation uses 125\,nm NaCl aerosols at 290\,K,
    $\bar{s}=0.054\%$, and
    $\xi=50\,\mu\mathrm{m}^{2}\,\mathrm{s}^{-1}$,
    giving $r_{\mathrm{c}}\simeq0.946\,\mu\mathrm{m}$
    and $s_{\mathrm{c}}\simeq0.0772\%$.
    Supersaturation is a fraction in all calculations
    and is converted to percent only in (\textbf{A}).
    The barrier height is distinct from the mean
    activation time.}
    \label{fig:kinetic_schematic}
\end{figure}

For subcritical mean supersaturation, $0<\bar{s}<s_{\mathrm{c}}$, the equation $s_{\mathrm{K}}(r)=\bar{s}$ has two positive roots: a stable haze radius $r_{\mathrm{h}}<r_{\mathrm{c}}$ and an unstable activation threshold $r_{\mathrm{u}}>r_{\mathrm{c}}$ (Fig.~\ref{fig:kinetic_schematic}\textit{A}). Between these radii, $s_{\mathrm{K}}(r)>\bar{s}$, so the mean environment opposes growth. Positive supersaturation fluctuations of sufficient amplitude and duration can overcome this opposition, allowing activation even when the mean supersaturation is below the critical value.

To construct the kinetic potential, consistent with \cite{arabas2017ccn,SantosGutierrez2024}, we express the growth law in terms of the scaled squared radius. For constant $\xi$,
\begin{equation}
    \frac{\mathrm{d}}{\mathrm{d}t}
    \left(\frac{r^2}{2\xi}\right)
    =\bar{s}-s_{\mathrm{K}}(r)+s'(t).
    \label{eq:kinetic_squared_radius_growth}
\end{equation}
We define the potential so that its negative gradient in this coordinate reproduces the deterministic growth tendency, $dU/d(r^{2}/2\xi)=s_{\mathrm{K}}(r)-\bar{s}$. Since $\mathrm{d}(r^2/(2\xi))=(r/\xi)\,\mathrm{d}r$, it then gives
$\mathrm{d}U/\mathrm{d}r=(r/\xi)
[s_{\mathrm{K}}(r)-\bar{s}]$.
The barrier height is the potential difference between the stable haze state and the unstable activation threshold, equivalent to the area between the K{\"o}hler curve and the mean-supersaturation line weighted by $r/\xi$:
\begin{equation}
    \begin{aligned}
        \Delta U
        &= U(r_{\mathrm{u}})-U(r_{\mathrm{h}})\\
        &= \frac{1}{\xi}\int_{r_{\mathrm{h}}}^{r_{\mathrm{u}}}
           [s_{\mathrm{K}}(r)-\bar{s}]\,r\,\mathrm{d}r\\
        &= \frac{1}{\xi}\biggl[
            a(r_{\mathrm{u}}-r_{\mathrm{h}})
            +b\left(\frac{1}{r_{\mathrm{u}}}
                    -\frac{1}{r_{\mathrm{h}}}\right)\\
        &\qquad\quad
            -\frac{\bar{s}}{2}
             (r_{\mathrm{u}}^2-r_{\mathrm{h}}^2)
        \biggr].
    \end{aligned}
    \label{eq:kinetic_barrier}
\end{equation}

Supersaturation is dimensionless, and $\xi$ has units of length squared per unit time. The factor $(r/\xi)\,\mathrm{d}r$ therefore gives $\Delta U$ units of time. These units follow from defining the potential in the scaled squared-radius coordinate $r^2/(2\xi)$. The barrier height is distinct from the mean activation time, which also depends on the supersaturation fluctuations and the escape-rate prefactor. Figure~\ref{fig:kinetic_schematic} illustrates the K{\"o}hler curve and corresponding potential, with a local minimum at $r_{\mathrm{h}}$ and a local maximum at $r_{\mathrm{u}}$. As $\bar{s}\to s_{\mathrm{c}}^{-}$, these radii merge at $r_{\mathrm{c}}$ and the barrier vanishes.

In a diffusion approximation, rapidly decorrelating supersaturation fluctuations are represented by Gaussian white noise with effective intensity $D_{\mathrm{eff}}\simeq\sigma_s^2\tau_s$, where $\sigma_s^2=\langle s'^2\rangle$ is the supersaturation variance along particle trajectories and $\tau_s$ is the corresponding integral correlation time. In the weak-noise limit, Kramers' theory gives the forward activation rate per haze particle. This forward rate approximates the net activation rate per haze particle, $P$, inferred from the steady-state balance below:

\begin{equation}
    P\simeq P_0
    \exp\left[-\frac{\Delta U}{\sigma_s^2\tau_s}\right],
    \label{eq:kinetic_escape_rate}
\end{equation}
where $P_0$ is a rate prefactor determined by the local potential curvatures~\cite{Hanggi1990}; both $P$ and $P_0$ have units of $\mathrm{s^{-1}}$. The dimensionless ratio $\Delta U/(\sigma_s^2\tau_s)$ plays the role of $\Delta E/(k_{\mathrm{B}}T)$ in thermal activation: a larger barrier suppresses activation, whereas stronger or more persistent fluctuations favor barrier crossing.

At statistically steady state, aerosol injection rate equals the net activation rate, and $P$ can be calculated as,
\begin{equation}
    P=\frac{J}{n_{\mathrm{h}}},
    \label{eq:kinetic_activation_proxy}
\end{equation}
where $J$ [cm$^{-3}$s$^{-1}$] is the aerosol injection rate and $n_{\mathrm{h}}$ is the haze particle number concentration. We therefore examine how $J/n_{h}$ varies with the kinetic potential barrier.

\begin{figure}[tbp]
    \centering
    \includegraphics[width=\linewidth]{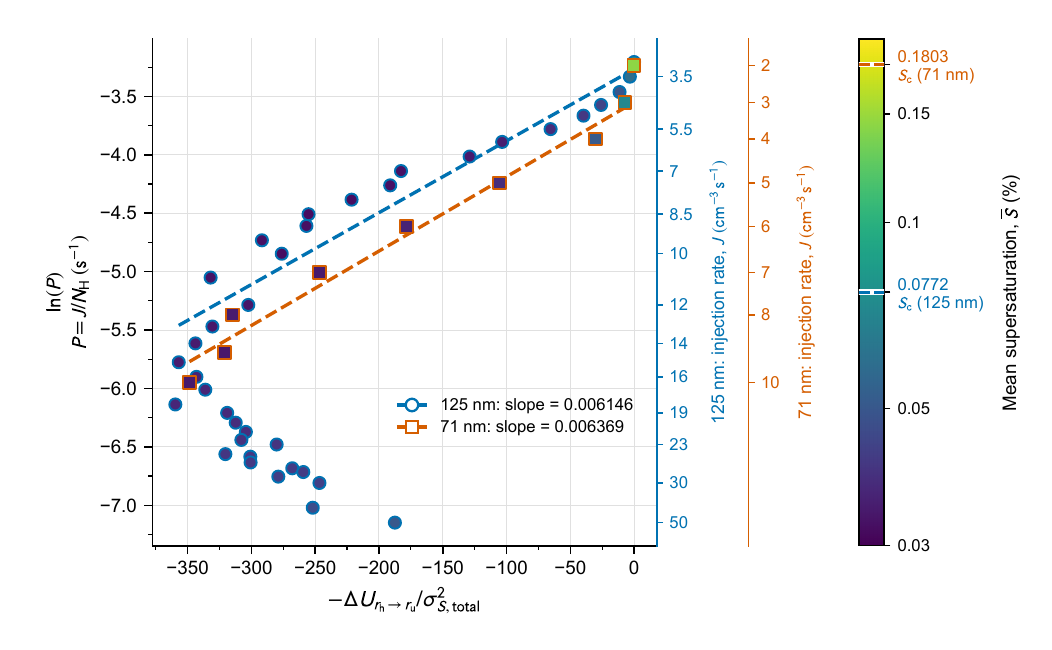}
    \caption{\textbf{Kinetic potential barrier for haze-to-cloud activation in LES.}
    Natural logarithm of the net activation rate per haze particle,
    $P=J/n_{\mathrm{h}}$, plotted against
    $X=-\Delta U/\sigma_{s,\mathrm{total}}^2$ for NaCl aerosols
    with dry diameters of 125\,nm (circles) and 71\,nm (squares).
    Here, $J$ is the aerosol injection rate, $n_{\mathrm{h}}$ is
    the haze particle number concentration, $\Delta U$ is the
    kinetic potential barrier, and $\sigma_{s,\mathrm{total}}^2$
    is the total spatial and temporal supersaturation variance.
    The blue and orange right-hand scales indicate injection rates
    at the corresponding $\ln(P)$ values for 125 and 71\,nm
    aerosols, respectively. Dashed lines show linear fits over
    injection rates of 3.5--16 and
    3--10\,$\mathrm{cm^{-3}\,s^{-1}}$, respectively; fitted slopes
    are given in the legend. Marker fill colors indicate mean
    supersaturation in percent, and dashed marks on the color bar
    indicate the critical supersaturations. Only cases with
    $0<\bar{s}<s_{\mathrm{c}}$ are shown.
    }
    \label{fig:kinetic_barrier}
\end{figure}

Figure~\ref{fig:kinetic_barrier} compares LES results for NaCl aerosols with dry diameters of 125 and 71\,nm. The K{\"o}hler parameters are evaluated at 290\,K, giving critical supersaturations of approximately 0.077\% and 0.180\%, respectively, and the barrier calculation uses $\xi=50\,\mu\mathrm{m}^{2}\,\mathrm{s}^{-1}$. For each subcritical case, we calculate $\Delta U$ from the simulated mean supersaturation based on Eq. \ref{eq:kinetic_barrier}, and plot $\ln(P)$ against $X=-\Delta U/\sigma_{s,\mathrm{total}}^2$, where $\sigma_{s,\mathrm{total}}$ is the total spatial and temporal standard deviation of supersaturation from LES. Supersaturation is expressed as a fraction in the calculation, so $X$ has units of time; the logarithm uses the numerical value of $P$ in $\mathrm{s^{-1}}$. For each dry size, fitting begins at the sampled injection rate immediately after the first case with subcritical mean supersaturation. The fitted intervals are 3.5--16 and 3--10\,$\mathrm{cm^{-3}\,s^{-1}}$ for 125 and 71\,nm aerosols, respectively.

Within these intervals, both datasets exhibit approximately linear relationships between $\ln(P)$ and $X$. Least-squares fits give positive slopes of $6.146\times10^{-3}\,\mathrm{s^{-1}}$ and $6.369\times10^{-3}\,\mathrm{s^{-1}}$, with $R^2=0.912$ and 0.979, for 125 and 71\,nm aerosols, respectively. Along the fitted branches, higher injection rates correspond to more negative $X$ and lower $\ln(P)$, indicating a larger kinetic barrier relative to the supersaturation variance and a smaller net activation rate per haze particle.

The fitted relationships for the net activation rate per haze particle can be compared with the Kramers prediction, assuming that this net rate is well approximated by the forward escape rate, $P_0$ and $\tau_s$ are approximately constant, and the plotted supersaturation variance matches the variance experienced along particle trajectories. Under these conditions,
Eq.~\ref{eq:kinetic_escape_rate} gives

\begin{equation}
    \ln(P)\simeq\ln(P_0)+\frac{X}{\tau_s}.
    \label{eq:kinetic_log_rate}
\end{equation}

The positive fitted slopes are compatible with this dependence: a less negative $X$ corresponds to a smaller barrier relative to the variance and favors escape for comparable prefactors and correlation times. Under the assumptions of Eq.~\ref{eq:kinetic_log_rate}, we estimate $\tau_s$ from the reciprocal of the fitted slope, obtaining approximately 163 and 157\,s for 125 and 71\,nm aerosols, respectively. These similar estimates are of the same order as the large-scale circulation timescales previously reported for the $\Pi$ Chamber~\cite{niedermeier2018observation,anderson2021effects,FahandezhSadi2026Correlations}.

For 125\,nm aerosols, the relationship departs from the fitted linear dependence above approximately $15\,\mathrm{cm^{-3}\,s^{-1}}$ (Fig.~\ref{fig:kinetic_barrier}). This departure coincides with the loss of clear bimodality as the size distribution becomes increasingly dominated by the haze mode (Fig.~\ref{fig:les_dsd} and Movie~S1). Over the shared injection interval of 3--10\,$\mathrm{cm^{-3}\,s^{-1}}$, the 125\,nm cases have less negative $X$ and higher $P$ than the 71\,nm cases, with $X$ varying by approximately 276 and 341\,s, respectively. The smaller variation of this kinetic measure for the larger dry particles is qualitatively consistent with the experimental size dependence: the intermodal minimum for 130\,nm aerosols remains nearly fixed as injection concentration increases, whereas the minima for 71 and 82\,nm aerosols shift more strongly (Fig.~\ref{fig:dsd_13K}\textit{E,F,H}). This comparison suggests a possible kinetic contribution to the size dependence of the intermodal minimum, although the relationship between $X$ and $d_{\min}$ remains to be established.

\FloatBarrier
\subsection*{Interpreting Experiments in Context of Barrier-Crossing Theory}

As a final result, we return to an observation from the experiments that is consistent with the proposed kinetic-potential activation concept. At $\Delta T=13\,\mathrm{K}$, the haze particle concentration increases monotonically with injection rate for each dry aerosol size (\textit{SI Appendix}, Fig.~\ref{fig:si_haze_concentration}\textit{A--D}). This is consistent with the expectation that mean supersaturation will decrease monotonically with increasing aerosol injection rate. Specifically, for fixed dry aerosol-particle size, decreasing the mean supersaturation within $0<\bar{s}<s_{\mathrm{c}}$ increases the kinetic barrier to activation. For comparable supersaturation fluctuation statistics, a larger barrier can slow activation and favor particle accumulation in the haze state. The steady-state balance $n_{\mathrm{h}}P=J$ illustrates this connection: a lower net activation rate per haze particle requires a larger haze population to sustain a given particle flux. The measured increase in haze concentration is therefore qualitatively consistent with this kinetic interpretation, under the assumption that the supersaturation fluctuations do not change strongly as aerosol injection rate is increased. Although not exclusively overlapping with this activation regime, the measurements of Anderson et al.~\cite{anderson2024droplet} do suggest that $\sigma_s$ is relatively uniform.

\begin{figure}[tbp]
    \centering
    \includegraphics[width=\linewidth]
    {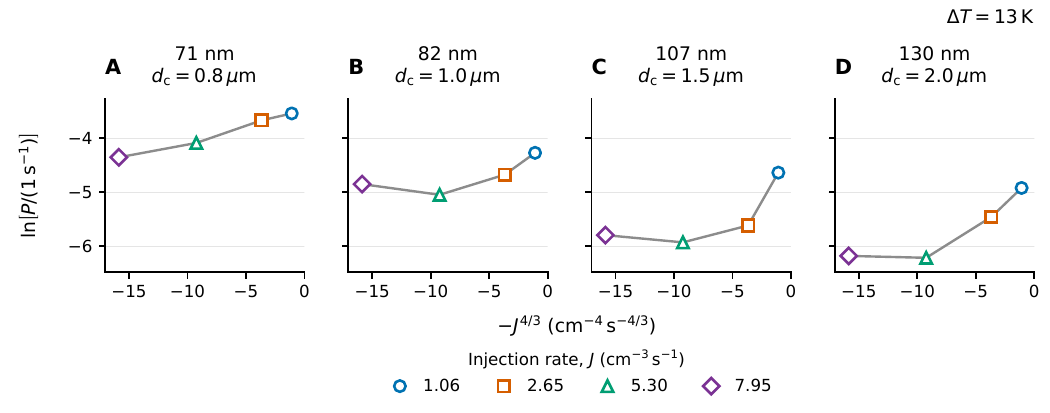}
    \caption{\textbf{Experimental test of an injection-based
    barrier-scaling hypothesis.}
    Natural logarithm of $P=J/n_{\mathrm{h}}$ versus $-J^{4/3}$
    at $\Delta T=13\,\mathrm{K}$ for dry NaCl mobility diameters
    of (\textbf{A}) 71, (\textbf{B}) 82, (\textbf{C}) 107,
    and (\textbf{D}) 130\,nm.
    Here, $J$ is the aerosol injection rate per unit chamber
    volume and $n_{\mathrm{h}}$ is the measured haze number
    concentration. Each point is calculated from a 10-min
    mean distribution by summing the original bin concentrations
    whose wet-diameter centers lie within the measurement range
    and below the corresponding critical diameter,
    $d_{\mathrm{c}}=0.8$, 1.0, 1.5, and
    $2.0\,\mu\mathrm{m}$, respectively.
    The nominal measured diameter range is
    $0.2$--$10\,\mu\mathrm{m}$.
    Open symbols identify injection rates of 1.06, 2.65,
    5.30, and $7.95\,\mathrm{cm^{-3}\,s^{-1}}$.
    The abscissa is a proposed surrogate for the negative
    variance-scaled barrier under the assumptions stated in
    the text.}
    \label{fig:experimental_barrier_scaling}
\end{figure}

Given this observed trend in the haze population, can we make a closer connection between the kinetic-potential theory and the Pi Chamber experiments? It is not currently possible to directly measure the supersaturation with sufficient accuracy to obtain $\bar s$ required to calculate $\Delta U$. But we can indirectly obtain its scaling with aerosol injection rate using the minimalist theory for the fast-microphysics regime \cite{shaw2023fast}. Specifically, in that limit the mean supersaturation is expected to be proportional to the phase relaxation time, and therefore inversely proportional to the product of the cloud droplet number concentration and the droplet mean radius: $\bar s \sim (n \bar r)^{-1}$. Using Equations 25 and 26 of Shaw et al.~\cite{shaw2023fast}, this implies $\bar s \sim J^{-4/3}$ for the fast-microphysics limit. As shown in the Supporting Information, as supersaturation approaches zero, i.e., for polluted, weakly-forced clouds, $\Delta U \sim \bar s^{-1}$. We therefore can use $-J^{4/3}$ as a surrogate for the $x$-axis of Figure \ref{fig:kinetic_barrier}, in order to confront the measurements with the theory. This is shown in Figure~\ref{fig:experimental_barrier_scaling}. For the four aerosol sizes there is generally a monotonic upward trend, consistent with the LES results in Figure \ref{fig:kinetic_barrier}. The increasing trends are more consistent with the linear expectation for the two smaller aerosol sizes, which is not surprising given that they have larger K\"ohler barriers. Finally, we emphasize that this extension to the experimental observations rests on four assumptions: 1) $\sigma_s^2$ is constant as $J$ changes; 2) The scaling of the potential barrier $\Delta U$ is restricted to $\bar s \rightarrow 0$; 3) The cloud properties in the Pi Chamber experiments follow the fast-microphysics scalings derived from a minimal model \cite{shaw2023fast}; 4) The only loss of haze particles in the cloud chamber is through activation, i.e., losses to walls or to scavenging are neglected. It is also recognized that the WELAS can suffer coincidence biases that increase the chance of underestimating the haze-droplet concentration measurement as $n_{\mathrm{h}}$ increases. Given these approximations, we find it remarkable that the experiments show semi-quantitative agreement with the predicted scaling, and we take this as further evidence in support of the potential-barrier theory.

\section*{Discussion and Atmospheric Implications}

This research has explored the implications of experiments in which haze-droplet and cloud-droplet populations are observed to coexist in a turbulent environment, even when only a single aerosol type exists, i.e., only a single activation supersaturation characterizes the system. The observation is in contrast with the typical assumption that all particles are activated when the critical supersaturation is exceeded. The results can be summarized as follows:

First, the diameter at which the haze-cloud minimum is observed is an indicator of the activation regime in which the aerosol-cloud system resides. The intermodal minimum observed in the experiments and simulations reported here depends on both dry aerosol size and aerosol loading. In the chamber experiments, increasing injection generally shifts the minimum toward smaller diameters for small aerosol sizes that have larger K\"ohler $s_c$ (i.e., 71 and 82\,nm aerosols).
The LES cases and published DNS~\cite{chandrakar2026supersaturation} show a similar displacement toward smaller sizes with increasing aerosol injection rate. A steady-state mean-supersaturation model demonstrates that a condensational growth bottleneck can produce a local minimum separating haze and cloud droplets, but decreasing the mean supersaturation for $\bar s > s_c$ shifts the minimum toward larger sizes, contrary to what is observed. Thus, the results taken together provide direct evidence that the mean supersaturation $\bar s < s_c$ over a wide range of experimental and simulated conditions in the Pi Chamber.

Second, when the mean supersaturation is less than the critical supersaturation, as apparently occurs under a wide range of conditions in both experiments and simulations, a Boltzmann-factor-type expression is able to describe the activation rate.

For both dry aerosol sizes examined, the logarithm of the net activation rate per haze particle, $P=J/n_{\mathrm h}$, varies approximately linearly with $-\Delta U/\sigma_{s,\mathrm{total}}^2$, where $\Delta U$ is the integrated K\"ohler barrier, over the range where bimodality exists. This dependence supports a barrier-crossing description under the assumptions of Eq.~\ref{eq:kinetic_log_rate}. Finally, we note that departure from the fitted linear dependence at higher injection rates coincides with the loss of clear bimodality, confirming that the relationship breaks down when supersaturation becomes negative.

These results suggest a refinement of the activation-regime picture developed by Prabhakaran et al.~\cite{Prabhakaran2020}. We distinguish two fluctuation-influenced regimes: one with mean supersaturation slightly above the critical value, $\bar{s}>s_{\mathrm c}$, and another with positive but subcritical mean supersaturation, $0<\bar{s}<s_{\mathrm c}$. The steady-state model examines the former, whereas the kinetic barrier model addresses the latter, where fluctuations enable particles to cross a barrier beyond which the mean environment supports further growth. We reserve the term fluctuation-dominated for mean-subsaturated conditions, $\bar{s}<0$, where fluctuations can enable activation, but the mean environment favors evaporation and return toward haze. This last regime lies outside the present finite-barrier escape description.

It's a reasonable question to ask whether natural clouds and fogs commonly reside in a microphysical state in which $\bar s < s_c$, and therefore can be described by the proposed activation theory. The classical picture, based on K\"ohler theory and models of closed, homogeneous parcels, is that aerosol particles with a critical supersaturation threshold below the peak supersaturation achieved near cloud base will activate into cloud droplets. However, many field measurements suggest that activated fractions for aerosol particles in the accumulation mode are less than unity, and even much less than unity in polluted environments~\cite{gillani1995field, ditas2012aerosols}. Often, observing an activated fraction significantly less than 1 is assumed to imply that the non-activated particles of a given size must have different chemical compositions, rendering their critical supersaturation too high for the environmental forcing. However, Ditas et al. found that the activated fraction could be interpreted as the result of supersaturation fluctuations~\cite{ditas2012aerosols}. In any case, these frequent observations imply that supersaturations in polluted clouds remain extremely low. This is widely recognized to be the result of competition for water vapor in weakly-forced environments. For example, in polluted fog, field observations indicate that water uptake by unactivated aerosol particles helps keep supersaturation low by competing with droplets for water vapor \cite{liu2026interstitial}. The results are consistent with laboratory experiments and simulations, consistent with those reported here, showing that activated fractions much less than unity occur even for identical aerosol particles, and are caused by turbulent fluctuations~\cite{Prabhakaran2020,shawon2021dependence,anderson2023enhancements,yang2025microphysics}. We therefore suggest that the fluctuation-driven activation theory proposed here could be widely applicable in atmospheric contexts. It would be attractive for coarse-resolution models precisely because it would not rely on directly resolving updraft speeds for activation, as is currently typical.

Applying the barrier-crossing framework to atmospheric clouds requires estimates of both mean supersaturation and the fluctuations experienced by aerosols. These quantities are difficult to measure and are incompletely resolved in coarse atmospheric models. Recently Kobayashi and Gotoh \cite{kobayashi2026large} showed that the response of the supersaturation PDF to changes in the cloud microphysical properties (through the phase relaxation time) is quite complex, with variance decreasing for more polluted conditions, but PDF tails becoming more pronounced. The subgrid-scale model developed and evaluated by Chandrakar et al.~\cite{chandrakar2026supersaturation} offers one possible route by representing coupled temperature and water-vapor fluctuations, their covariance, and phase-change effects, together with Lagrangian droplet growth. Its evaluation against cloud-chamber DNS provides a basis for investigating whether modeled supersaturation histories can supply the statistics required by the kinetic barrier framework. Further evaluation should encompass polydisperse aerosols, different chemical compositions, and transient atmospheric conditions. Recent research~\cite{kuang2025theoretical} has proposed using advanced optical nephelometer systems to indirectly measure effective supersaturation fluctuations down to the one-second level by observing light scattering from interstitial and activated aerosols, which would be immensely helpful in quantifying the input parameters needed for the barrier-crossing theory proposed here.

Simplifying the barrier calculation could further facilitate its application in atmospheric models, so we explored the possibility of relating the barrier $\Delta U$ to $s_c$ using a closed-form expression rather than the integral in Eq.~\ref{eq:kinetic_barrier}. For fixed K{\"o}hler parameters and $\xi$, and defining $\tilde{s}=\bar{s}/s_{\mathrm c}$, the potential barrier has the behavior $\Delta U\propto \tilde{s}^{-1}$ as $\tilde{s}\to0^{+}$ and $\Delta U\propto(1-\tilde{s})^{3/2}$ as $\tilde{s}\to1^{-}$. These limiting forms of Eq.~\ref{eq:kinetic_barrier} are derived in the \textit{SI Appendix}. Replacing the full barrier with these approximations, however, preserves the approximately linear relationship between $\ln(P)$ and $X$ only over narrow ranges. The $\bar{s}/s_{\mathrm c}\approx 0$ approximation matches more of the LES data than the $\bar{s}/s_{\mathrm c}\approx1$ approximation, but the full integral expression Eq.~\ref{eq:kinetic_barrier} provides the best fit over the full range of conditions examined when bimodal haze-cloud DSDs exist. We therefore have retained the full integrated barrier for the quantitative analysis and expect that its broader applicability also makes it a useful starting point for atmospheric applications.

Several research questions remain concerning the kinetic potential theory description of activation. The supersaturation variance used here combines spatial and temporal variability, whereas the effective noise intensity depends on the variance and correlation time experienced along particle trajectories. Lagrangian diagnostics are therefore needed to test the inferred timescales and assess the relationship between net activation and barrier crossing. To illustrate the challenge, the reciprocal fitted slopes correspond to timescales of approximately 160\,s for both aerosol sizes. These values are of similar order as the large-scale circulation time in the flow, but are substantially longer than the Lagrangian supersaturation integral correlation times reported in cloud-chamber DNS, e.g., 2.08\,s under clean conditions and 0.76\,s under polluted conditions~\cite{chandrakar2026supersaturation}. Although the simulation conditions differ from the experiments, the different magnitudes of the inferred and simulated time scales indicate that identifying the reciprocal fitted slopes with a rigorously-defined supersaturation correlation time will require further research. This will impact the ability to quantitatively apply Eq.~\ref{eq:kinetic_log_rate}.

Finally, the dependence of $\sigma_s^2$ on haze and cloud populations needs to be more thoroughly understood; specifically, the complete collapse of the cloud mode suggests not only that $\bar{s}$ continues to get smaller, but that fluctuations themselves are quenched, consistent with previous theoretical treatments \cite{Chandrakar2016}.

We note in closing that the activation framework is also complementary to kinetic potential descriptions of drizzle initiation~\cite{mcgraw2026analytic}. Connecting the haze-to-cloud transition with subsequent precipitation formation could support a common statistical-physics description of aerosol--cloud--precipitation interactions. With further validation, this intriguing possibility could provide a physical basis for representing cloud droplet activation and precipitation formation in coarse-resolution weather and climate models.

\section*{Materials and Methods}

The $\Pi$ chamber is a cylindrical enclosure with a height of $1\,\mathrm{m}$, a diameter of $2\,\mathrm{m}$, and a volume of approximately $3.14\,\mathrm{m^3}$. The temperatures of the upper and lower boundaries and the cylindrical sidewall are independently controlled. A warmer, humid lower boundary and a cooler, humid upper boundary drive turbulent Rayleigh--B\'enard convection. Mixing of air from these boundaries generates supersaturation through the nonlinear temperature dependence of saturation vapor pressure. Continuous aerosol input supports a statistically steady particle population when input and removal balance, with gravitational settling and wall deposition providing particle sinks~\cite{Chandrakar2016}.

NaCl aerosols were generated from solution and dried before size selection. The aerodynamic diameters selected by the AAC were converted to the dry mobility diameters reported in the Experimental Overview. The volumetric aerosol injection flow rate was $Q_{\mathrm{in}}=5\,\mathrm{L\,min^{-1}}$. The corresponding number input per unit chamber volume was $J_{\mathrm{in}}=Q_{\mathrm{in}}C_{\mathrm{src}}/V$, where $C_{\mathrm{src}}$ is the number concentration in the injected air stream and $V$ is the chamber volume, with flow rate and volume expressed in consistent units. The particle concentration within the chamber also depends on particle removal.

The WELAS sensing head was positioned $25\,\mathrm{cm}$ below the ceiling. Wet particle diameters, $d$, were measured over the range $0.2$--$10\,\mu\mathrm{m}$ at a sample flow rate of $5\,\mathrm{L\,min^{-1}}$ and a recording frequency of $1\,\mathrm{Hz}$. Measurements were collected for $10\,\mathrm{min}$ for each experimental condition.

In the external sampling configuration used for comparison, particles passed through an approximately $60\,\mathrm{cm}$ tube connecting the chamber interior to the instrument. Part of this tube lay within the chamber wall and part was exposed to the laboratory environment. Heat exchange along this path can change the temperature and relative humidity of the sampled air, potentially causing evaporation or condensational growth of aqueous particles~\cite{Biswas1987}. This thermodynamic modification can occur without the addition of outside air.

Bin number concentrations were first averaged over each 10-min measurement interval under steady conditions. Each averaged bin concentration was then divided by the total measured particle number concentration, $C_n$, within the $0.2$--$10\,\mu\mathrm{m}$ measurement range and by that bin's logarithmic width, $\Delta\log_{10}d=\log_{10}(d_{\mathrm{R}}/d_{\mathrm{L}})$, where $d_{\mathrm{L}}$ and $d_{\mathrm{R}}$ are the lower and upper bin edges.
The resulting normalized number distribution per logarithmic diameter interval, $\mathrm{d}C_n/C_n\mathrm{d}\log_{10}(d)$, was plotted against droplet diameter on a logarithmic axis.

Haze and cloud particle number concentrations were calculated using the same size criterion in the experiments and LES. For each dry aerosol size, bins were classified according to their center wet radii, $r_i=d_i/2$, relative to the corresponding K{\"o}hler critical radius, $r_{\mathrm{c}}=d_{\mathrm{c}}/2$. The haze and cloud concentrations were $n_{\mathrm{h}}=\sum_{r_i<r_{\mathrm{c}}}n_i$ and $n_{\mathrm{C}}=\sum_{r_i\geq r_{\mathrm{c}}}n_i$,
respectively, where $n_i$ is the averaged number concentration in bin $i$. The adopted critical wet diameters for the experimental dry mobility diameters of 71, 82, 107, and 130\,nm were 0.8, 1.0, 1.5, and $2.0\,\mu\mathrm{m}$,
respectively. For the LES dry diameters of 125 and 71\,nm, the corresponding thresholds were 1.89 and $0.8\,\mu\mathrm{m}$. These thresholds provide an operational separation of the haze and cloud populations by size.

\section*{Data Availability}

Data required to reproduce figures
have been deposited in Digital Commons (after acceptance we will provide a link).

\section*{Acknowledgments}

We are grateful to Ernie Lewis and Steve Krueger for helpful discussions about haze-cloud bimodality during the early stages of this research. This work was supported by the US National Science Foundation under grant AGS-2113060. S. P. Singh was supported by Simons Foundation Grant PD-Grant-01249402. F. Yang was supported by the DOE-SC BER program under Contract DE-SC0012704. K. K. Chandrakar was supported by the NSF National Center for Atmospheric Research, a major facility sponsored by the US National Science Foundation under Cooperative Agreement 1852977.

\section*{Author Contributions}

HFS, RAS, and FY led the conceptualization and formal analysis. HFS, JA, SPS, SVS, and JMY performed the experiments. KKC, and FY ran the simulations. HFS and RAS wrote the original draft. All authors reviewed and edited the draft.

\section*{Declaration of Interests}

The authors declare no competing interests.

\clearpage
\bibliographystyle{unsrtnat}
\bibliography{references}

\clearpage
\appendix
\setcounter{equation}{0}
\setcounter{figure}{0}
\setcounter{table}{0}
\renewcommand{\theequation}{S\arabic{equation}}
\renewcommand{\thefigure}{S\arabic{figure}}
\renewcommand{\thetable}{S\arabic{table}}
\renewcommand{\theHequation}{S.\arabic{equation}}
\renewcommand{\theHfigure}{S.\arabic{figure}}
\renewcommand{\theHtable}{S.\arabic{table}}
\section*{Supporting Information}
\subsection*{Comparison of Internal and External WELAS Sampling}

\begin{figure}[tbp]
    \centering
    \includegraphics[width=0.80\textwidth]{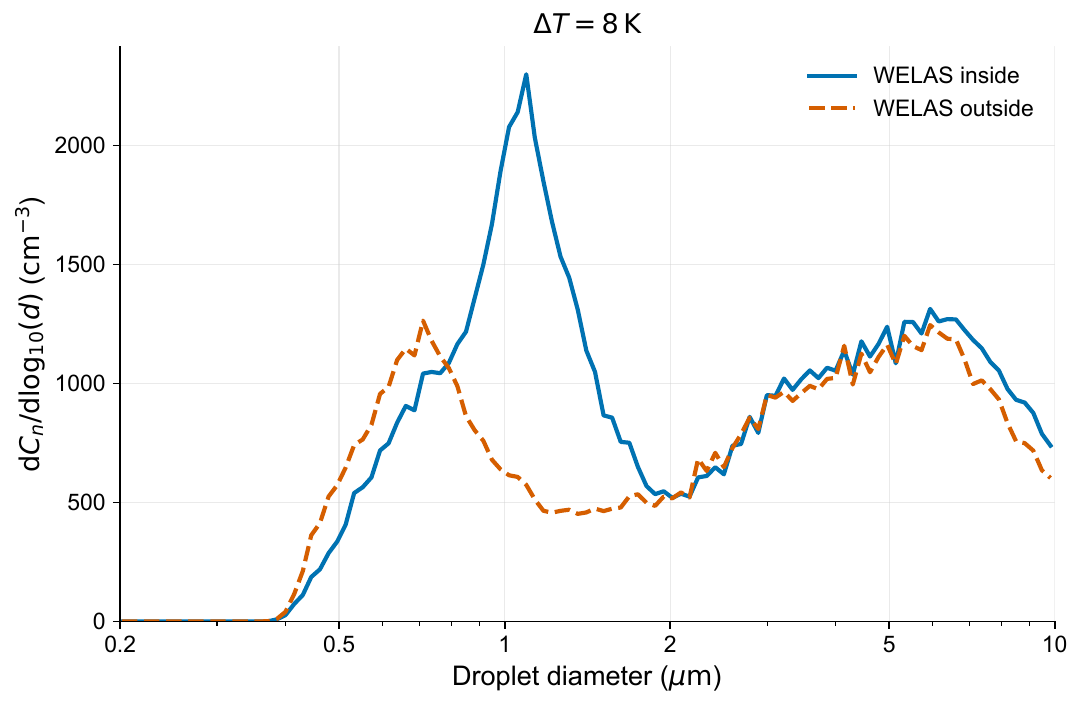}
    \caption{\textbf{Comparison of internal and external WELAS sampling.}
    Time-averaged wet particle number size distributions measured
    with the WELAS sensing head inside the chamber (blue solid
    line) and outside the chamber (orange dashed line), with
    external sampling through an approximately
    $60\,\mathrm{cm}$ transfer tube.
    This separate sampling comparison used 130\,nm NaCl aerosols,
    $\Delta T=8\,\mathrm{K}$, an aerosol injection concentration
    of 100k\,$\mathrm{particles\,cm^{-3}}$ (k denotes $10^3$),
    and an aerosol injection flow rate of
    $2\,\mathrm{L\,min^{-1}}$.
    Each curve represents 600 samples recorded at
    $1\,\mathrm{Hz}$ over a 10-min interval.
    The ordinate is
    $\mathrm{d}C_n/\mathrm{d}\log_{10}d$, with units of
    $\mathrm{cm^{-3}}$, obtained by dividing each averaged
    bin concentration by its logarithmic width.
    The distributions retain absolute number concentrations
    over the nominal $0.2$--$10\,\mu\mathrm{m}$ measurement
    range. The diameter axis is logarithmic.}
    \label{fig:si_welas_sampling}
\end{figure}

Figure~\ref{fig:si_welas_sampling} compares two separate 10-min
records obtained with the WELAS sensing head inside and outside
the chamber under the conditions specified in the caption.
Bin number concentrations were averaged over each record and
divided by their individual logarithmic bin widths, preserving
differences in absolute particle number concentration.
In the external record, the small-particle peak occurs at
approximately $0.71\,\mu\mathrm{m}$, compared with
$1.09\,\mu\mathrm{m}$ in the internal record; the cloud-mode
peak occurs near $5.94\,\mu\mathrm{m}$ in both.
Because the records were obtained separately, temporal variability
may also contribute to their differences. These differences motivate
internal sampling for the experiments reported in the main text.

\subsection*{Particle Size Distributions at $\Delta T=11\,\mathrm{K}$}

\begin{figure}[tbp]
    \centering
    \includegraphics[width=\linewidth]{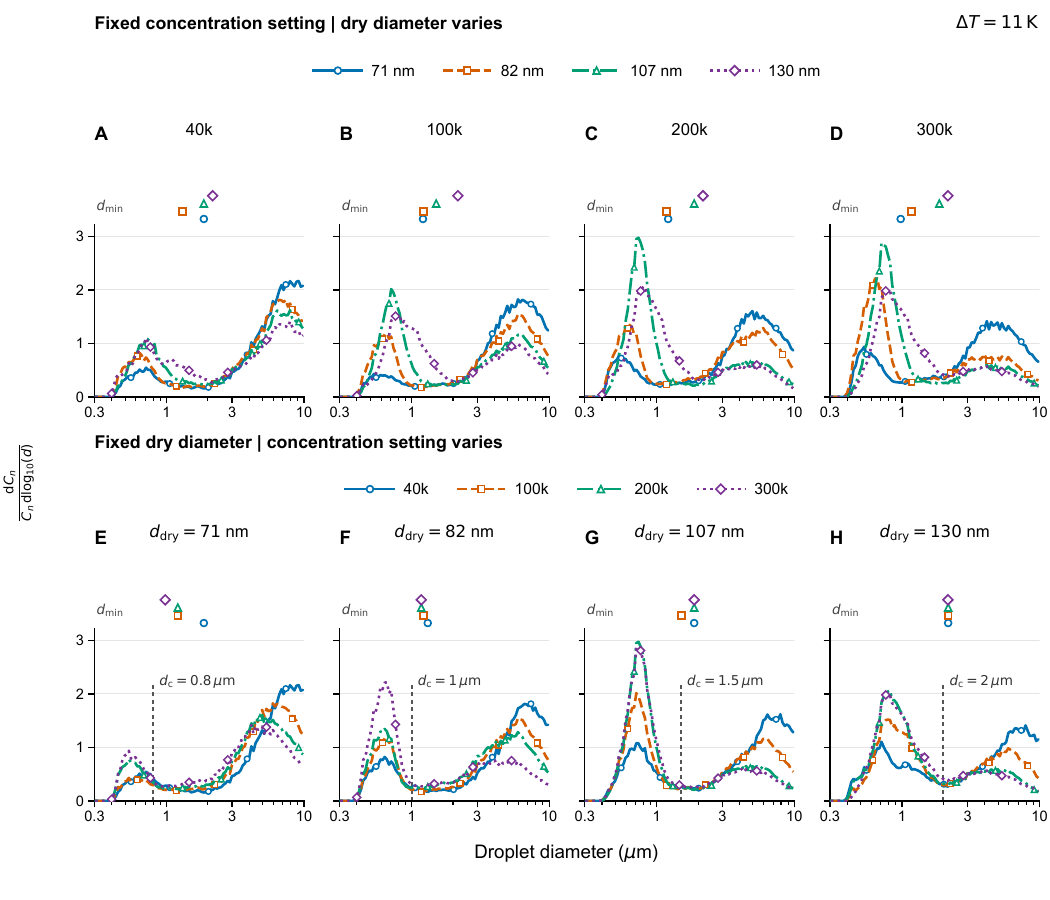}
    \caption{\textbf{Haze and cloud modes and the intermodal minimum at
    $\Delta T=11\,\mathrm{K}$.}
    Normalized wet particle size distributions measured using NaCl
    aerosols; each curve represents a 10-min average.
    (\textbf{A--D}) Dry mobility diameters of 71, 82, 107, and
    130\,nm compared at fixed aerosol injection concentrations of
    40k, 100k, 200k, and
    300k\,$\mathrm{particles\,cm^{-3}}$, respectively, where
    k denotes $10^3$. Injection concentrations refer to the
    incoming air stream.
    (\textbf{E--H}) The same 16 distributions regrouped at fixed
    dry mobility diameters of 71, 82, 107, and 130\,nm,
    respectively, with injection concentration varied within each
    panel. Colors, line styles, and marker shapes identify dry
    aerosol diameter in the top row and injection concentration in
    the bottom row, as specified by the corresponding legends.
    The ordinate is
    $\frac{1}{C_n}\frac{\mathrm{d}C_n}{\mathrm{d}\log_{10}d}$, where
    $C_n$ is the total measured particle number concentration within
    $0.2$--$10\,\mu\mathrm{m}$. Each bin concentration is
    normalized by $C_n$ and its logarithmic bin width.
    Open symbols above the panels mark the intermodal minimum,
    $d_{\min}$; their vertical offsets are for readability and
    do not represent concentration. Gray dashed vertical lines
    in (\textbf{E--H}) indicate the adopted K{\"o}hler critical
    diameters, $d_{\mathrm{c}}=0.8$, 1.0, 1.5, and
    $2.0\,\mu\mathrm{m}$, respectively.}
    \label{fig:si_dsd_11K}
\end{figure}

Figure~\ref{fig:si_dsd_11K} presents the normalized particle size
distributions at $\Delta T=11\,\mathrm{K}$ for the same dry aerosol
sizes and injection concentrations examined at
$\Delta T=13\,\mathrm{K}$ in the main text. The response of the
intermodal minimum to injection concentration depends on dry aerosol
size. For 71\,nm aerosols, $d_{\min}$ decreases from approximately
$1.87$ to $0.98\,\mu\mathrm{m}$ as the injection concentration
increases from 40k to 300k\,$\mathrm{particles\,cm^{-3}}$.
The minimum decreases only modestly for 82\,nm aerosols, varies
nonmonotonically for 107\,nm aerosols, and remains nearly fixed at
$2.17\,\mu\mathrm{m}$ for 130\,nm aerosols. Thus, the contrast
between the injection sensitivity of the minimum for 71\,nm aerosols
and its nearly constant position for 130\,nm aerosols is also evident
at this lower temperature difference.

\subsection*{Haze Concentration versus Aerosol Injection Rate}

\begin{figure}[htbp]
    \centering
    \includegraphics[width=\linewidth]
    {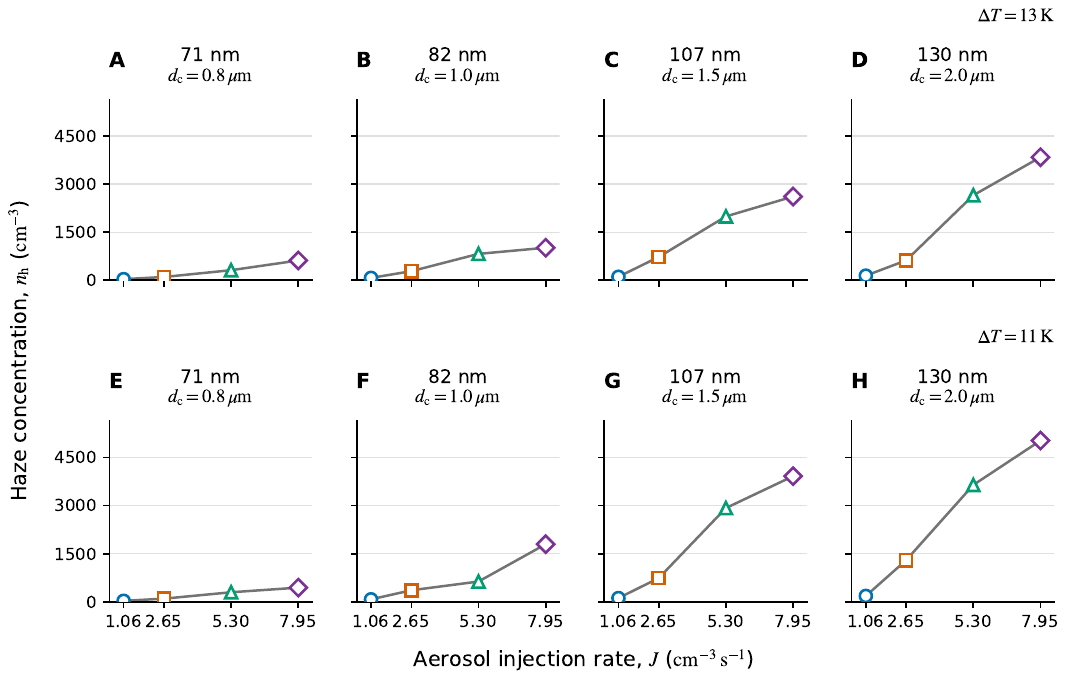}
    \caption{\textbf{Experimental haze concentration versus
    aerosol injection rate at two temperature gradients.}
    Time-averaged haze particle number concentration,
    $n_{\mathrm{h}}$, versus aerosol injection rate per
    unit chamber volume, $J$.
    (\textbf{A--D}) $\Delta T=13\,\mathrm{K}$.
    (\textbf{E--H}) $\Delta T=11\,\mathrm{K}$.
    Columns correspond to dry NaCl mobility diameters of
    71, 82, 107, and 130\,nm, respectively.
    Haze concentrations are obtained by summing the original
    bin number concentrations for center wet diameters below
    the corresponding adopted K{\"o}hler critical diameters,
    $d_{\mathrm{c}}=0.8$, 1.0, 1.5, and
    $2.0\,\mu\mathrm{m}$, respectively, within the nominal
    $0.2$--$10\,\mu\mathrm{m}$ measurement range.
    Each symbol represents a 10-min measurement.
    The four injection rates are approximately 1.06, 2.65,
    5.30, and $7.95\,\mathrm{cm^{-3}\,s^{-1}}$.
    Open symbols denote the measured conditions. All panels share the
    same concentration scale.}
    \label{fig:si_haze_concentration}
\end{figure}

Figure~\ref{fig:si_haze_concentration} shows the time-averaged
haze particle number concentration, $n_{\mathrm{h}}$, at
$\Delta T=13$ and $11\,\mathrm{K}$ for dry NaCl mobility
diameters of 71, 82, 107, and 130\,nm. For each 10-min
measurement, the original bin number concentrations were
summed over bins whose center wet diameters were below
the corresponding K{\"o}hler critical diameter, following
the classification described in Materials and Methods.
These sums retain the absolute haze number concentration.
At $\Delta T=13\,\mathrm{K}$, $n_{\mathrm{h}}$ increases
monotonically over the four aerosol injection rates for
each dry size. The corresponding $11\,\mathrm{K}$
measurements provide a comparison under weaker thermal
forcing.

\subsection*{Size-Bin Resolution of the Experimental and LES Distributions}

\subsubsection*{Experimental distributions}

Near the reported intermodal minima, from approximately 0.94 to $2.16\,\mu\mathrm{m}$, the WELAS diameter-bin widths are approximately 0.03--$0.08\,\mu\mathrm{m}$. Here, one bin interval denotes one step between adjacent bin centers. For 71\,nm aerosols at $\Delta T=13\,\mathrm{K}$, the decrease in $d_{\min}$ from approximately 2.01 to $0.94\,\mu\mathrm{m}$ spans about 21 bin intervals. For 82\,nm aerosols, the decrease from approximately 1.88 to $1.21\,\mu\mathrm{m}$ spans about 12 intervals. These larger displacements therefore extend across multiple size bins. By comparison, the variation from approximately 1.81 to $2.01\,\mu\mathrm{m}$ for 107\,nm aerosols and the increase from approximately 0.94 to $1.05\,\mu\mathrm{m}$ for 71\,nm aerosols each span only about three bin intervals. These smaller variations are interpreted cautiously.

\subsubsection*{LES distributions}

The LES size grid has four bins per doubling of particle mass. Because particle mass is proportional to the cube of diameter, adjacent diameter bins differ by a factor of $2^{1/12}\simeq1.0595$, corresponding to approximately a 5.95\% increase between adjacent bin centers. The approximate diameter-bin widths near minima of 1.56, 1.75, and $3.49\,\mu\mathrm{m}$ are 0.09, 0.10, and $0.20\,\mu\mathrm{m}$, respectively. For cases A--C in Fig.~\ref{fig:les_dsd} of the main text, the intermodal minimum decreases from approximately 3.49 to 1.75 and $1.56\,\mu\mathrm{m}$, respectively. The A-to-C displacement spans approximately 14 bin intervals: approximately 12 intervals from A to B and two intervals from B to C. Thus, the overall displacement extends across multiple size bins, while the smaller B-to-C change is more sensitive to size discretization. These bin counts quantify the displacement relative to the size grid. They do not establish numerical convergence or exclude the influence of numerical diffusion associated with size-space or spatial advection.

\subsection*{Logarithmic Size Distribution and Its Extrema}

The main-text distribution $f(r)$ is particle number concentration
per unit wet radius. We define the number concentration per unit
natural logarithm of radius by
\begin{equation}
    \begin{aligned}
        \mathrm{d}n
        &=f(r)\,\mathrm{d}r
        =g(\ln r)\,\mathrm{d}\ln r,\\
        g(\ln r)&=r f(r),
    \end{aligned}
    \label{eq:si_log_density_conversion}
\end{equation}
because $\mathrm{d}\ln r=\mathrm{d}r/r$.
For base-10 logarithmic diameter bins, $d=2r$ gives
\begin{equation}
    \frac{\mathrm{d}n}{\mathrm{d}\log_{10}d}
    =\ln(10)\,g(\ln r).
    \label{eq:si_log_density_base10}
\end{equation}
The constant factor $\ln(10)$ changes only the vertical scale.
Normalization by total particle number concentration likewise
leaves the extrema unchanged.

For a constant supersaturation $s>s_{\mathrm{c}}$, the steady
number-flux solution is
\begin{equation}
    f(r)=\frac{c_k}{\xi}\,
    \frac{r}{s-a/r+b/r^3},
    \label{eq:si_radius_density}
\end{equation}
where $c_k>0$ is the number flux through radius space.
Using $\tilde{r}=r/r_{\mathrm{c}}$ and
$\tilde{s}=s/s_{\mathrm{c}}$, together with
$a=3s_{\mathrm{c}}r_{\mathrm{c}}/2$ and
$b=s_{\mathrm{c}}r_{\mathrm{c}}^3/2$, gives
\begin{equation}
    \begin{aligned}
        g(\ln r)
        &=\frac{2c_k r_{\mathrm{c}}^2}{\xi s_{\mathrm{c}}}
          \frac{\tilde{r}^5}{D(\tilde{r})},\\
        D(\tilde{r})
        &=2\tilde{s}\tilde{r}^3-3\tilde{r}^2+1.
    \end{aligned}
    \label{eq:si_dimensionless_log_density}
\end{equation}
For $\tilde{s}>1$, $D(\tilde{r})>0$ for all positive radii.
Since both $r$ and $\ln r$ increase with $\tilde{r}$, the
stationary points can be found by differentiating with respect
to $\tilde{r}$:
\begin{equation}
    \begin{aligned}
        \frac{\mathrm{d}}{\mathrm{d}\tilde{r}}
        \left[\frac{\tilde{r}^5}{D(\tilde{r})}\right]
        &=
        \frac{\tilde{r}^4}{D(\tilde{r})^2}
        \left[5D(\tilde{r})-\tilde{r}D'(\tilde{r})\right]\\
        &=
        \frac{\tilde{r}^4}{D(\tilde{r})^2}
        \left(4\tilde{s}\tilde{r}^3
        -9\tilde{r}^2+5\right).
    \end{aligned}
    \label{eq:si_log_density_derivative}
\end{equation}
Thus, the positive stationary radii satisfy
\begin{equation}
    4\tilde{s}\tilde{r}^3-9\tilde{r}^2+5=0.
    \label{eq:si_log_density_extrema}
\end{equation}

\textbf{Existence of distinct extrema.}
The cubic in Eq.~\ref{eq:si_log_density_extrema} is positive
at zero and tends to positive infinity at large radius.
Its positive local minimum occurs at
$\tilde{r}=3/(2\tilde{s})$, where its value is
$5-27/(4\tilde{s}^2)$.
Two distinct positive roots therefore exist only when this
value is negative. Within the supercritical regime, this requires
\begin{equation}
    1<\tilde{s}<\sqrt{\frac{27}{20}}\simeq1.162.
    \label{eq:si_log_density_range}
\end{equation}
The derivative changes from positive to negative at the smaller
root and from negative to positive at the larger root. These
roots locate the local maximum and minimum, respectively.

\textbf{Limit as $\tilde{s}\to1^{+}$.}
At $\tilde{s}=1$, the stationary-point equation factorizes as
\begin{equation}
    4\tilde{r}^3-9\tilde{r}^2+5
    =(\tilde{r}-1)
     (4\tilde{r}^2-5\tilde{r}-5)=0.
\end{equation}
The larger positive root gives the limiting minimum:
\begin{equation}
    \lim_{\tilde{s}\to1^{+}}\tilde{r}_{\min}
    =\frac{5+\sqrt{105}}{8}\simeq1.906.
    \label{eq:si_log_minimum_low_limit}
\end{equation}
This is a limit from above; the supercritical solution does
not extend through the growth bottleneck at $\tilde{s}=1$.

\textbf{Coalescence of the extrema.}
At coalescence, the stationary-point cubic and its derivative
both vanish:
\begin{equation}
    \begin{aligned}
        4\tilde{s}\tilde{r}^3-9\tilde{r}^2+5&=0,\\
        12\tilde{s}\tilde{r}^2-18\tilde{r}&=0.
    \end{aligned}
\end{equation}
For positive $\tilde{r}$, the second equation gives
$\tilde{r}=3/(2\tilde{s})$. Substitution into the first gives
$\tilde{s}=\sqrt{27/20}$ and $\tilde{r}=\sqrt{5/3}$.
Consequently,
\begin{equation}
    \lim_{\tilde{s}\to\sqrt{27/20}^{-}}\tilde{r}_{\min}
    =\sqrt{\frac{5}{3}}\simeq1.291.
    \label{eq:si_log_minimum_merge_limit}
\end{equation}
At coalescence there is no distinct maximum or minimum.
For larger $\tilde{s}$, the logarithmic density increases
monotonically with radius.

\textbf{Direction of the shift.}
Implicit differentiation of
Eq.~\ref{eq:si_log_density_extrema} along the minimum branch gives
\begin{equation}
    \frac{\mathrm{d}\tilde{r}_{\min}}{\mathrm{d}\tilde{s}}
    =
    -\frac{4\tilde{r}_{\min}^3}
    {12\tilde{s}\tilde{r}_{\min}^2-18\tilde{r}_{\min}}<0,
\end{equation}
because the larger root lies above $3/(2\tilde{s})$.
The minimum therefore moves to smaller radii as $\tilde{s}$
increases. Its position is bounded by
\begin{equation}
    \sqrt{\frac{5}{3}}
    <\frac{r_{\min}}{r_{\mathrm{c}}}
    <\frac{5+\sqrt{105}}{8},
\end{equation}
with the endpoints approached in the limits above.

\subsection*{Kinetic Potential Barrier}

\subsubsection*{Definition and Units of the Kinetic Potential}

The kinetic potential is defined from the deterministic part of the growth law in the main text. Supersaturation fluctuations provide the forcing for barrier crossing and are treated separately from the potential. For constant $\xi$ and fixed mean supersaturation $\bar{s}$, the deterministic part of the condensational growth law is
\begin{equation}
    \frac{\mathrm{d}r}{\mathrm{d}t}
    =\frac{\xi}{r}
    [\bar{s}-s_{\mathrm{K}}(r)].
    \label{eq:si_deterministic_radius_growth}
\end{equation}
Define the scaled squared-radius coordinate
\begin{equation}
    q=\frac{r^2}{2\xi},
    \qquad
    \frac{\mathrm{d}q}{\mathrm{d}r}=\frac{r}{\xi}.
    \label{eq:si_scaled_radius_coordinate}
\end{equation}
Applying the chain rule gives
\begin{equation}
    \begin{aligned}
        \frac{\mathrm{d}q}{\mathrm{d}t}
        &=\frac{\mathrm{d}q}{\mathrm{d}r}
          \frac{\mathrm{d}r}{\mathrm{d}t}\\
        &=\frac{r}{\xi}\,
          \frac{\xi}{r}
          [\bar{s}-s_{\mathrm{K}}(r)]\\
        &=\bar{s}-s_{\mathrm{K}}(r).
    \end{aligned}
    \label{eq:si_deterministic_scaled_growth}
\end{equation}
Thus, this coordinate removes the radius-dependent factor
$\xi/r$ from the growth equation.

We define the kinetic potential so that deterministic motion
in $q$ follows its negative gradient:
$\mathrm{d}q/\mathrm{d}t=-\mathrm{d}U/\mathrm{d}q$.
Comparing this definition with
Eq.~\ref{eq:si_deterministic_scaled_growth} gives
\begin{equation}
    \frac{\mathrm{d}U}{\mathrm{d}q}
    =s_{\mathrm{K}}(r)-\bar{s}.
    \label{eq:si_potential_definition}
\end{equation}
This definition ensures that the potential decreases along
deterministic trajectories:
\begin{equation}
    \begin{aligned}
        \frac{\mathrm{d}U}{\mathrm{d}t}
        &=\frac{\mathrm{d}U}{\mathrm{d}q}
          \frac{\mathrm{d}q}{\mathrm{d}t}\\
        &=-[\bar{s}-s_{\mathrm{K}}(r)]^2
        \leq0.
    \end{aligned}
\end{equation}

Expressing the same potential as a function of radius and
applying the chain rule once more gives
\begin{equation}
    \begin{aligned}
        \frac{\mathrm{d}U}{\mathrm{d}r}
        &=\frac{\mathrm{d}U}{\mathrm{d}q}
          \frac{\mathrm{d}q}{\mathrm{d}r}\\
        &=[s_{\mathrm{K}}(r)-\bar{s}]
          \frac{r}{\xi}.
    \end{aligned}
    \label{eq:si_radius_potential_gradient}
\end{equation}
The potential increment is therefore
\begin{equation}
    \begin{aligned}
        \mathrm{d}U
        &=\frac{\mathrm{d}U}{\mathrm{d}r}\,\mathrm{d}r\\
        &=\frac{r}{\xi}
          [s_{\mathrm{K}}(r)-\bar{s}]\,\mathrm{d}r.
    \end{aligned}
    \label{eq:si_potential_increment}
\end{equation}
This establishes the radius-dependent weight $r/\xi$ in
the barrier integral.

For $0<\bar{s}<s_{\mathrm{c}}$, the stable haze radius
$r_{\mathrm{h}}$ and unstable activation threshold
$r_{\mathrm{u}}$ satisfy $s_{\mathrm{K}}(r)=\bar{s}$.
Between these radii, $s_{\mathrm{K}}(r)>\bar{s}$ and
$\mathrm{d}U/\mathrm{d}r>0$. Growing from
$r_{\mathrm{h}}$ toward $r_{\mathrm{u}}$ therefore requires
moving uphill in the potential. Integrating
Eq.~\ref{eq:si_potential_increment} between these radii
gives the barrier in Eq.~\ref{eq:si_weighted_barrier}.

Finally, $q$ has units of time because $r^2$ has units of
length squared and $\xi$ has units of length squared per
unit time. Equation~\ref{eq:si_potential_definition} shows
that $\mathrm{d}U/\mathrm{d}q$ is dimensionless, so $U$
has the same units as $q$. Equivalently,
\begin{equation}
    [\Delta U]
    =\frac{\mathrm{length}^2}
    {\mathrm{length}^2/\mathrm{time}}
    =\mathrm{time}.
\end{equation}
The barrier height is distinct from the mean activation
time, which also depends on the fluctuation statistics
and the escape-rate prefactor. The effective noise intensity $D_{\mathrm{eff}}
\simeq\sigma_s^2\tau_s$ also has units of time, so the
ratio $\Delta U/D_{\mathrm{eff}}$ in the main-text
escape-rate expression is dimensionless.

\subsubsection*{Limiting Forms of the Kinetic Barrier}

We use the approximate K{\"o}hler equilibrium supersaturation
$s_{\mathrm K}(r)=a/r-b/r^3$, where $a$ and $b$ represent
the curvature and solute contributions, respectively.
The coefficient $\xi$ is the condensational growth
coefficient.

For $0<\bar{s}<s_{\mathrm c}$, the stable haze
radius $r_{\mathrm h}$ and unstable activation
threshold $r_{\mathrm u}$ satisfy
$s_{\mathrm K}(r)=\bar{s}$.
The kinetic barrier is
\begin{equation}
    \begin{aligned}
        \Delta U
        &=\frac{1}{\xi}
        \int_{r_{\mathrm h}}^{r_{\mathrm u}}
        [s_{\mathrm K}(r)-\bar{s}]\,r\,\mathrm dr\\
        &=\frac{1}{\xi}
        \int_{r_{\mathrm h}}^{r_{\mathrm u}}
        \left(
            a-\frac{b}{r^2}-\bar{s}r
        \right)\mathrm dr\\
        &=\frac{1}{\xi}\biggl[
            a(r_{\mathrm u}-r_{\mathrm h})
            +b\left(
                \frac{1}{r_{\mathrm u}}
                -\frac{1}{r_{\mathrm h}}
            \right)\\
        &\qquad\quad
            -\frac{\bar{s}}{2}
            (r_{\mathrm u}^2-r_{\mathrm h}^2)
        \biggr].
    \end{aligned}
    \label{eq:si_weighted_barrier}
\end{equation}

We define $\gamma=\bar{s}/s_{\mathrm c}$ and
hold $a$, $b$, and $\xi$ fixed.
The critical quantities satisfy
$r_{\mathrm c}=\sqrt{3b/a}$ and
$s_{\mathrm c}=2a/(3r_{\mathrm c})$.
Supersaturation is expressed as a fraction,
so $\Delta U$ has units of time.

\textbf{Low mean supersaturation, $\gamma\to0^{+}$.}

As $\bar{s}\to0^{+}$, the smaller root approaches
the radius where $s_{\mathrm K}(r)=0$:
\begin{equation}
    r_{\mathrm h}\to\sqrt{\frac{b}{a}}
    =\frac{r_{\mathrm c}}{\sqrt{3}}.
\end{equation}
The larger root grows without bound. At large
radius, the solute term becomes negligible,
giving $a/r_{\mathrm u}\simeq\bar{s}$ and
\begin{equation}
    r_{\mathrm u}\sim\frac{a}{\bar{s}}
    =\frac{3r_{\mathrm c}}{2\gamma}.
\end{equation}

In Eq.~\ref{eq:si_weighted_barrier}, the terms
involving $r_{\mathrm h}$ and the reciprocal
radii remain bounded. The leading contributions
are therefore $a r_{\mathrm u}$ and
$-\bar{s}r_{\mathrm u}^2/2$.
Substituting $r_{\mathrm u}\sim a/\bar{s}$ gives
\begin{equation}
    \begin{aligned}
        \Delta U
        &\sim\frac{1}{\xi}
        \left(
            a r_{\mathrm u}
            -\frac{\bar{s}}{2}r_{\mathrm u}^2
        \right)\\
        &\sim\frac{1}{\xi}
        \left(
            \frac{a^2}{\bar{s}}
            -\frac{a^2}{2\bar{s}}
        \right)\\
        &=\frac{a^2}{2\xi\bar{s}}\\
        &=\frac{9s_{\mathrm c}r_{\mathrm c}^2}
        {8\xi\gamma}.
    \end{aligned}
    \label{eq:si_barrier_low_gamma}
\end{equation}
Thus, the kinetic barrier diverges as
$\gamma^{-1}$ when the mean supersaturation
approaches zero.

\textbf{Near-critical mean supersaturation,
$\gamma\to1^{-}$.}

Define $\epsilon=1-\gamma$.
Both equilibrium radii approach $r_{\mathrm c}$
as $\epsilon\to0^{+}$.
At the critical point,
\begin{equation}
    s_{\mathrm K}'(r_{\mathrm c})=0,
    \qquad
    s_{\mathrm K}''(r_{\mathrm c})
    =-\frac{3s_{\mathrm c}}{r_{\mathrm c}^2}.
\end{equation}
A quadratic expansion about $r_{\mathrm c}$
therefore gives
\begin{equation}
    s_{\mathrm K}(r)-\bar{s}
    \simeq s_{\mathrm c}
    \left[
        \epsilon
        -\frac{3(r-r_{\mathrm c})^2}
        {2r_{\mathrm c}^2}
    \right].
    \label{eq:si_dimensional_expansion}
\end{equation}

Setting this expression to zero gives
\begin{equation}
    r_{\mathrm h}\simeq r_{\mathrm c}-\ell,
    \qquad
    r_{\mathrm u}\simeq r_{\mathrm c}+\ell,
\end{equation}
where
\begin{equation}
    \ell=r_{\mathrm c}
    \sqrt{\frac{2\epsilon}{3}}
\end{equation}
is the radial half-width of the interval.

Because this interval shrinks around
$r_{\mathrm c}$, the weight $r/\xi$ can be
replaced by $r_{\mathrm c}/\xi$ to leading order.
Substitution into the barrier integral gives
\begin{equation}
    \begin{aligned}
        \Delta U
        &\sim\frac{s_{\mathrm c}r_{\mathrm c}}{\xi}
        \int_{r_{\mathrm c}-\ell}^{r_{\mathrm c}+\ell}
        \left[
            \epsilon
            -\frac{3(r-r_{\mathrm c})^2}
            {2r_{\mathrm c}^2}
        \right]\mathrm dr\\
        &=\frac{s_{\mathrm c}r_{\mathrm c}}{\xi}
        \left(
            2\epsilon\ell
            -\frac{\ell^3}{r_{\mathrm c}^2}
        \right)\\
        &=\frac{4s_{\mathrm c}r_{\mathrm c}}
        {3\xi}\,\epsilon\ell.
    \end{aligned}
\end{equation}
The last step uses
$\ell^2=2r_{\mathrm c}^2\epsilon/3$.
Substituting for $\ell$ and
$\epsilon=1-\gamma$ then gives
\begin{equation}
    \begin{aligned}
        \Delta U
        &\sim\frac{4s_{\mathrm c}r_{\mathrm c}^2}
        {3\xi}\sqrt{\frac{2}{3}}\,
        (1-\gamma)^{3/2}\\
        &=\frac{8a r_{\mathrm c}}{9\xi}
        \sqrt{\frac{2}{3}}\,
        (1-\gamma)^{3/2}.
    \end{aligned}
    \label{eq:si_barrier_near_critical}
\end{equation}
Thus, the kinetic barrier vanishes as
$(1-\gamma)^{3/2}$ when the stable haze state
and unstable activation threshold merge at
the critical radius.

\clearpage

\clearpage

\clearpage

\subsection*{Supporting Movie}

\noindent\textbf{Movie S1.} \textbf{LES size distributions across the
aerosol-injection series.}
The movie shows 52 simulations with injection rates increasing
from 0.5 to 30\,$\mathrm{cm^{-3}\,s^{-1}}$ for 125\,nm NaCl
aerosols under fixed thermal forcing. Each frame displays a
distribution averaged over the chamber interior and seven
snapshots. The ordinate is
$\frac{1}{C_n}\frac{\mathrm{d}C_n}{\mathrm{d}\log_{10}d}$, where $C_n$
is the total particle concentration over the modeled diameter
range and $d$ is wet particle diameter. The lower panels show
mean supersaturation, intermodal-minimum diameter, and cloud-mode
peak diameter across the injection-rate series; filled symbols
identify the case displayed in the upper panel. Dashed lines
indicate $d_{\mathrm{c}}=1.89\,\mu\mathrm{m}$ and
$s_{\mathrm{c}}\simeq0.077\%$ in the corresponding panels.
Playback advances through separate injection-rate cases and
does not represent temporal evolution within a single simulation.

\end{document}